\documentclass[aps,prl,twocolumn,superscriptaddress,showpacs,floatfix,nofootinbib]{revtex4-2}
\usepackage[utf8]{inputenc}   % Unicode input (e.g. moiré typed directly)

\usepackage{amsmath,amssymb,amsfonts,bm,amsthm,mathtools}
\usepackage{graphicx}
\usepackage{dcolumn}
\usepackage{xcolor}
\usepackage{algorithm}  \usepackage{algpseudocode}
\usepackage[colorlinks=true,linkcolor=blue,citecolor=blue,urlcolor=blue]{hyperref}
\usepackage{etoolbox}
\makeatletter
\def\doauthor#1#2#3{%
  \ignorespaces#1\unskip\@listcomma
  \begingroup
   #3%
  \@if@empty{#2}{\endgroup{}{}}{\endgroup{\comma@space}{}\split@fmnotes{#2}}%
  \space \@listand
}%
\def\split@fmnotes#1{%
  \begingroup
   \def\@join##1##2##3{##2\@if@empty{##2}{}{\comma@space}\frontmatter@footnote{##3}}%
   #1%
  \endgroup
}%
\let\orig@fnsymbol\@fnsymbol
\def\@fnsymbol#1{\ifnum#1=5 \ensuremath{\|}\else\orig@fnsymbol{#1}\fi}% last corresponding author: \| (double bar) instead of the fifth symbol
\makeatother

\newtheorem{theorem}{Theorem}[section]
\newcommand{\E}{\mathbb E}
\newcommand{\Var}{\operatorname{Var}}
\newcommand{\Cov}{\operatorname{Cov}}
\newcommand{\Tr}{\operatorname{tr}}

\newcommand{\norm}[1]{\lVert#1\rVert}

\newcommand{\ii}{\mathrm{i}}
\newcommand{\dd}{\mathrm{d}}
\newcommand{\Sh}{\widehat S}
\newcommand{\Fh}{\widehat F}
\newcommand{\K}{\mathcal K}

\begin{document}

\title{Accurate and scalable simulation of quantum many-body dynamics by~pooling~across~time}

\author{Yi-Ran Xue}
\thanks{These authors contributed equally to this work.}
\affiliation{National Laboratory of Solid State Microstructures and Department of Physics, Nanjing University, Nanjing 210093, China}
\affiliation{Department of Physics, University of Massachusetts, Amherst, MA 01003, USA}

\author{Chenan Wei}
\thanks{These authors contributed equally to this work.}
\email{chenanwei@umass.edu}
\affiliation{National Laboratory of Solid State Microstructures and Department of Physics, Nanjing University, Nanjing 210093, China}
\affiliation{Department of Physics, University of Massachusetts, Amherst, MA 01003, USA}
\affiliation{A. Alikhanyan National Science Laboratory, Br. Alikhanian 2, Yerevan 0036, Armenia}
\affiliation{Institute of Theoretical Physics, Faculty of Physics, University of Warsaw, Pasteura 5, 02-093 Warsaw, Poland}

\author{Yuxuan Zhang}
\email{zhangyx@comp.nus.edu.sg}
\affiliation{Department of Computer Science, National University of Singapore, Singapore 117417}
\affiliation{Department of Physics, National University of Singapore, Singapore 117551}
\affiliation{Institute of Physics, \'{E}cole Polytechnique F\'{e}d\'{e}rale de Lausanne (EPFL), CH-1015 Lausanne, Switzerland}
\affiliation{Department of Physics, Princeton University, Princeton, NJ 08544, USA}

\author{Baigeng Wang}
\email{bgwang@nju.edu.cn}
\affiliation{National Laboratory of Solid State Microstructures and Department of Physics, Nanjing University, Nanjing 210093, China}
\affiliation{Collaborative Innovation Center of Advanced Microstructures, Nanjing University, Nanjing 210093, China}
\affiliation{Jiangsu Physical Science Research Center, Nanjing University, Nanjing 210093, China}
\author{Rui Wang}
\email{rwang89@nju.edu.cn}
\affiliation{National Laboratory of Solid State Microstructures and Department of Physics, Nanjing University, Nanjing 210093, China}
\affiliation{Collaborative Innovation Center of Advanced Microstructures, Nanjing University, Nanjing 210093, China}
\affiliation{Jiangsu Physical Science Research Center, Nanjing University, Nanjing 210093, China}
\affiliation{Hefei National Laboratory, Hefei 230088, People's Republic of China }

\date{\today}

\begin{abstract}
Simulating the real-time dynamics of quantum many-body systems is a long-standing challenge, particularly in higher dimensions and at late times, where entanglement can grow rapidly. Neural-network quantum states (NQS) can represent highly entangled states, yet a fundamental obstacle has long persisted: finite-sample noise biases each variational update, and the accumulation of these biases limits the accessible evolution time. 
Here we introduce lag-corrected moment pooling (LAMP), which suppresses this bias by pooling estimates of the quantum geometric tensor and variational force across successive time steps and correcting for the resulting lag. 
On the three-dimensional diamond lattices used to claim quantum advantage, LAMP is more accurate than the quantum annealer and reaches a thousand spins with independently cross-validated accuracy. 
On densely connected bicliques with volume-law entanglement, where traditional tensor networks are no longer efficient, LAMP still outperforms the quantum annealer, reaching sizes beyond the quantum annealer's embedding limit, with polynomial cost scaling over the sizes studied.
In time-crystal simulations, LAMP reaches times at which standard neural-network evolution diverges, at an order of magnitude lower cost. Applications to moir\'e materials and molecules demonstrate its broader scope. 
These results expand the range of strongly entangled dynamics accessible to classical simulation and raise the bar for demonstrating quantum advantage.
\end{abstract}

\maketitle

% ---------------- Main text (PRL: no numbered sections; bold run-in paragraph heads) ----------------

\paragraph*{\normalfont\bfseries Introduction.}
The real-time evolution of interacting quantum systems underlies phenomena ranging from thermalization and driven phases of matter to chemical reactions. Scalable and accurate computation of time-dependent observables and correlations remains a formidable challenge for numerical methods. The Hilbert space grows exponentially with system size, and the buildup of entanglement during evolution can undermine the compact representations on which classical simulations rely, particularly beyond one dimension and at long times~\cite{eisert2010area}. On the other hand, quantum processors offer a direct route to realizing many-body dynamics, and experiments on quantum analog and digital simulators have reported quantum advantages over classical simulations~\cite{king2025beyond}. However, whether these advantages persist as classical algorithms improve remains an open question.

\begin{figure*}[t]
  \centering
  \includegraphics[width=\textwidth]{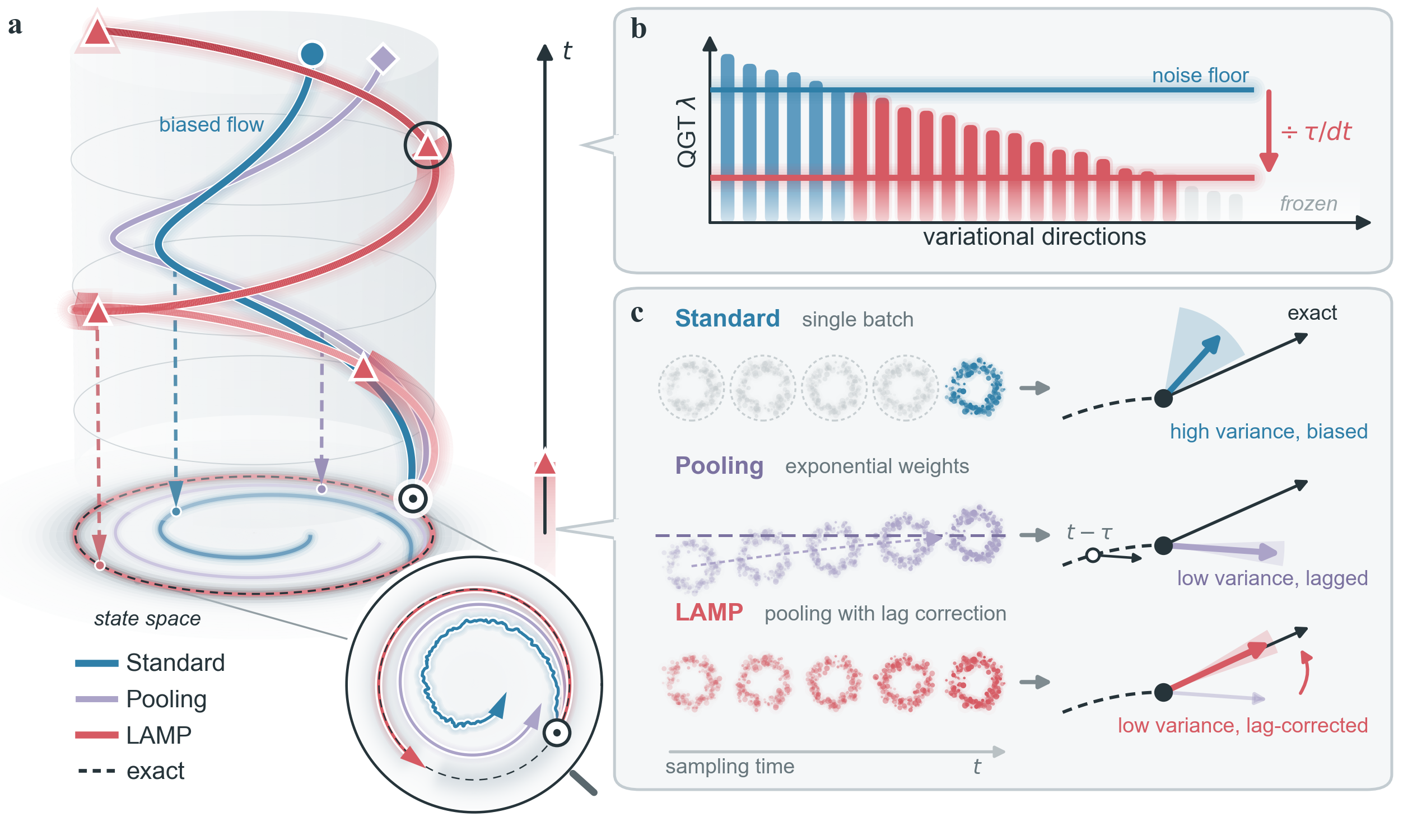}
  \caption{\label{fig:lamp}
    \textbf{Lag-corrected moment pooling (LAMP).}
    \textbf{a}.~Real-time trajectories unfolded in time, with their paths in state space shown on the base. The standard trajectory follows a biased flow and departs from the exact evolution, whereas LAMP tracks it. Markers denote states at equal time intervals, and red shading marks the pooling window.
    \textbf{b}.~Eigenvalue spectrum of the quantum geometric tensor $S$. In the arrow label, $\tau/dt$ is the mean batch age in evaluation intervals. For independent batches at a fixed state, pooling divides entry variances by $K_{\rm eff}=1+2\tau/dt$ and standard deviations by $\sqrt{K_{\rm eff}}$~(Supplementary Information Sec.~S7).
    \textbf{c}.~Batches entering one step (left) and the resulting step direction (right). A single-batch step is biased and has a high variance. Exponentially weighted pooling reduces the variance, but the resulting direction corresponds to the state at $t-\tau$. LAMP pools the tensor and force in the same way and removes this lag with the correction $u-\bar u$.}
\end{figure*}
Neural-network quantum states (NQS) provide an expressive representation of many-body wavefunctions and have delivered state-of-the-art ground-state results for materials such as frustrated magnets, interacting electrons and molecules~\cite{carleo2017solving,pfau2020abinitio,hermann2020deep,chen2024empowering,xue2026lowvariance}. Their extension to real-time evolution~\cite{carleo2012localization,carleo2017solving} promises a route to studying strongly entangled dynamics~\cite{calabrese2005evolution,kim2013ballistic,polkovnikov2011colloquium,eisert2015quantum} and benchmarking quantum-annealing experiments~\cite{schmitt2020quantum,schmitt2022quantum,mendes2023highly,nys2024abinitio,king2023quantum,king2025beyond}. Yet a fundamental obstacle has long persisted. In ground-state optimization, subsequent updates can steer the state back toward an energy minimum. In real-time evolution, each update instead sets the starting point for the next, so errors can accumulate along the trajectory. In particular, inverting a finite-sample estimate of the quantum geometric tensor can bias the variational update even when the underlying Monte Carlo estimators are unbiased~\cite{hofmann2022role,sinibaldi2023unbiasing}. The cumulative effect is especially costly in slow quantum anneals, where errors must be controlled over many time steps~\cite{schmitt2025simulating,king2025beyond,fu2026towards}. Despite recent advances~\cite{sinibaldi2023unbiasing,sinibaldi2026time,krinitsin2026time}, controlling this bias at a feasible sampling cost remains a bottleneck for simulations at large scales and long times.

In this work, we overcome this obstacle by introducing lag-corrected moment pooling (LAMP). The key observation is that successive time steps sample nearly the same state, so the configurations drawn at earlier steps still carry information that conventional integrators discard. LAMP therefore turns the history of the dynamics into a resource and pools the tensor and force over preceding steps. However, because this memory describes earlier states, pooling alone would lag behind the evolving state, so LAMP uses the pooled velocities themselves to correct for this delay. Pooling suppresses the sampling bias at a fixed batch size. Because the pooled moments combine all batches within a window of fixed physical length, the sampling cost per unit time does not grow when the time step is refined, whereas that of a single-batch solve does. LAMP is therefore particularly useful where the relevant energy scales, and with them the required number of time steps, grow with system size~\cite{wiersema}, and where the number of parameters approaches the batch that each step can afford. At comparable accuracy, LAMP cuts the sampling cost of long-time dynamics by one or more orders of magnitude in our benchmarks.

We first apply LAMP to the quantum annealing experiments behind recent quantum advantage claims by D-Wave~\cite{king2025beyond}, where it completes long anneals on which standard time-dependent variational Monte Carlo (t-VMC) fails or requires far larger batches in three different lattice geometries: diamond, cylinder, and cubic dimer.
Notably, previous neural-network simulations of these experiments~\cite{mauron2025challenging,wiersema} were limited to smaller lattices, whereas LAMP reaches diamond lattices of up to 1000 spins at modest cost, with results cross-validated against tensor-network simulations~\cite{tindall2026dynamics}. As with the experiments behind earlier claims of quantum advantage and utility~\cite{arute2019quantum,zhong2020quantum,madsen2022quantum,kim2023evidence,pan2022solving,tindall2024efficient,begusic2024fast,oh2024classical}, these anneals are therefore amenable to classical simulation.

Densely connected spin glasses pose a considerably greater challenge, because their annealing dynamics builds up much stronger entanglement.
Their entanglement follows a volume law~\cite{eisert2010area,king2025beyond,deng2017quantum}, and they are still regarded as beyond classical reach~\cite{king2025beyond,king2025comment}. In this setting, LAMP simulates biclique spin glasses at a larger scale and higher accuracy than the experiments we ran on the latest processor of D-Wave, and we find the extrapolated computational cost remains practical and grows polynomially in the system size. These results show that even highly entangled quantum annealing dynamics can remain accessible to classical neural-network simulation, further raising the bar for demonstrating quantum advantage.

Moreover, LAMP applies to a broad range of real-time dynamics, including discrete time crystals, a quench of moiré MoTe$_2$ and a field-driven molecule. LAMP carries over from lattice spins to electrons in materials and molecules because the geometric tensor and force govern the variational dynamics in each case. The same pooling rule works across different Hamiltonians, neural-network architectures and sampling schemes. LAMP thus turns the expressivity of neural networks into reliable long-time quantum dynamics.

\paragraph*{\normalfont\bfseries Pooling across time suppresses the sampling bias of real-time dynamics.}
The time-dependent variational principle (TDVP)~\cite{mclachlan1964variational,haegeman2011time} projects Schr\"odinger evolution onto the changes that a neural state $|\psi_\theta\rangle$ can represent. The parameter velocity obeys $S\dot\theta=-\mathrm{i}F$ in units with $\hbar=1$. The quantum geometric tensor $S$~\cite{sorella1998green} measures the overlap between state changes generated by different parameters, and the force $F$ measures their coupling to the Hamiltonian $H$. Both are covariances over configurations $x$ drawn with probability proportional to $|\psi_\theta(x)|^2$, where $\psi_\theta(x)=\langle x|\psi_\theta\rangle$. With logarithmic derivatives $O_i(x)=\partial_{\theta_i}\log\psi_\theta(x)$ and local energy $E_{\rm loc}(x)=\langle x|H|\psi_\theta\rangle/\psi_\theta(x)$, their entries are $S_{ij}=\langle(\delta O_i)^*\,\delta O_j\rangle$ and $F_i=\langle(\delta O_i)^*\,\delta E_{\rm loc}\rangle$. Here the brackets denote that average, $\delta A=A-\langle A\rangle$, and the star denotes complex conjugation.

Estimating these covariances from a finite batch can bias the velocity. With a stabilizing shift $\epsilon I$ ($\epsilon>0$, $I$ the identity), exact moments give $v=-\mathrm{i}(S+\epsilon I)^{-1}F$. In a batch of $B$ configurations, a fluctuation in the estimated tensor $\hat S$ changes how the inverse weights the force $\hat F$ from that same batch. Even for unbiased moment estimates, the velocity bias is generally of order $1/B$ at fixed dimension and shift (Methods). At fixed $B$, smaller time steps follow this biased field more closely, so the error can persist to the end of the evolution (Fig.~\ref{fig:lamp}\textbf{a} and Supplementary Information Sec.~S5).

Successive steps sample nearby states, so a batch drawn at one velocity evaluation still carries information about the next. LAMP pools the tensor and force before inversion (Algorithm~\ref{alg:lamp} in Methods). Averaging velocities from separate solves would carry their individual biases into the average. After startup, the new batch receives weight $\beta$ and the preceding average weight $1-\beta$, with $0<\beta\leq1$. The pooled tensor $\bar S$ and force $\bar F$ give the velocity $u=-\mathrm{i}(\bar S+\epsilon I)^{-1}\bar F$.

Holding the state and Hamiltonian fixed isolates the statistical gain. For independent batches, variances add with the squared pooling weights. A tensor or force entry with single-batch variance $V_B$ thus has stationary pooled variance $V=[\beta/(2-\beta)]V_B$, corresponding to an effective number of independent batches $K_{\rm eff}=(2-\beta)/\beta$. Pooling divides the joint covariances of the tensor and force estimates, and hence the leading inverse bias, by $K_{\rm eff}$. For unbiased estimates, the root-mean-square error and mean bias of $u$ obey
\begin{equation}
 \begin{aligned}
  \bigl(\mathbb E\|u-v\|^2\bigr)^{1/2}
    &\leq \frac{C_{\rm rms}}{\sqrt{B K_{\rm eff}}},\\
  \|\mathbb E u-v\|
    &\leq \frac{C}{B K_{\rm eff}} .
 \end{aligned}
 \label{eq:pooled-velocity-bounds}
\end{equation}
Here $\mathbb E$ averages over batches, $\|\cdot\|$ is the Euclidean norm, and $C_{\rm rms}$ and $C$ are independent of $B$ and $\beta$ under the moment conditions in Methods. Each evaluation draws only $B$ fresh configurations and gains a factor of $K_{\rm eff}$ in the bias bound.

Along a trajectory, the same history that helps resolve weak tensor directions also makes the pooled velocity lag behind the evolving state. For evaluations spaced by $dt$, the exponential weights give a mean batch age $\tau=dt(1-\beta)/\beta$, so $K_{\rm eff}=1+2\tau/dt$ (Fig.~\ref{fig:lamp}\textbf{b}). LAMP estimates the lag by comparing $u$ with its own exponential average $\bar u$. Adding their difference back to $u$ gives the corrected velocity $d=2u-\bar u$ (Fig.~\ref{fig:lamp}\textbf{c} and Supplementary Information Sec.~S4). Finer steps allow a shorter physical window to contain more batches from nearby states. When the window shrinks to zero while the number of evaluations it spans grows without bound, LAMP converges to the exact-moment trajectory over a fixed evolution time at fixed $B$ (Supplementary Information, Theorem~S5.1).

\begin{figure*}[t]
\centering
\includegraphics[width=\textwidth]{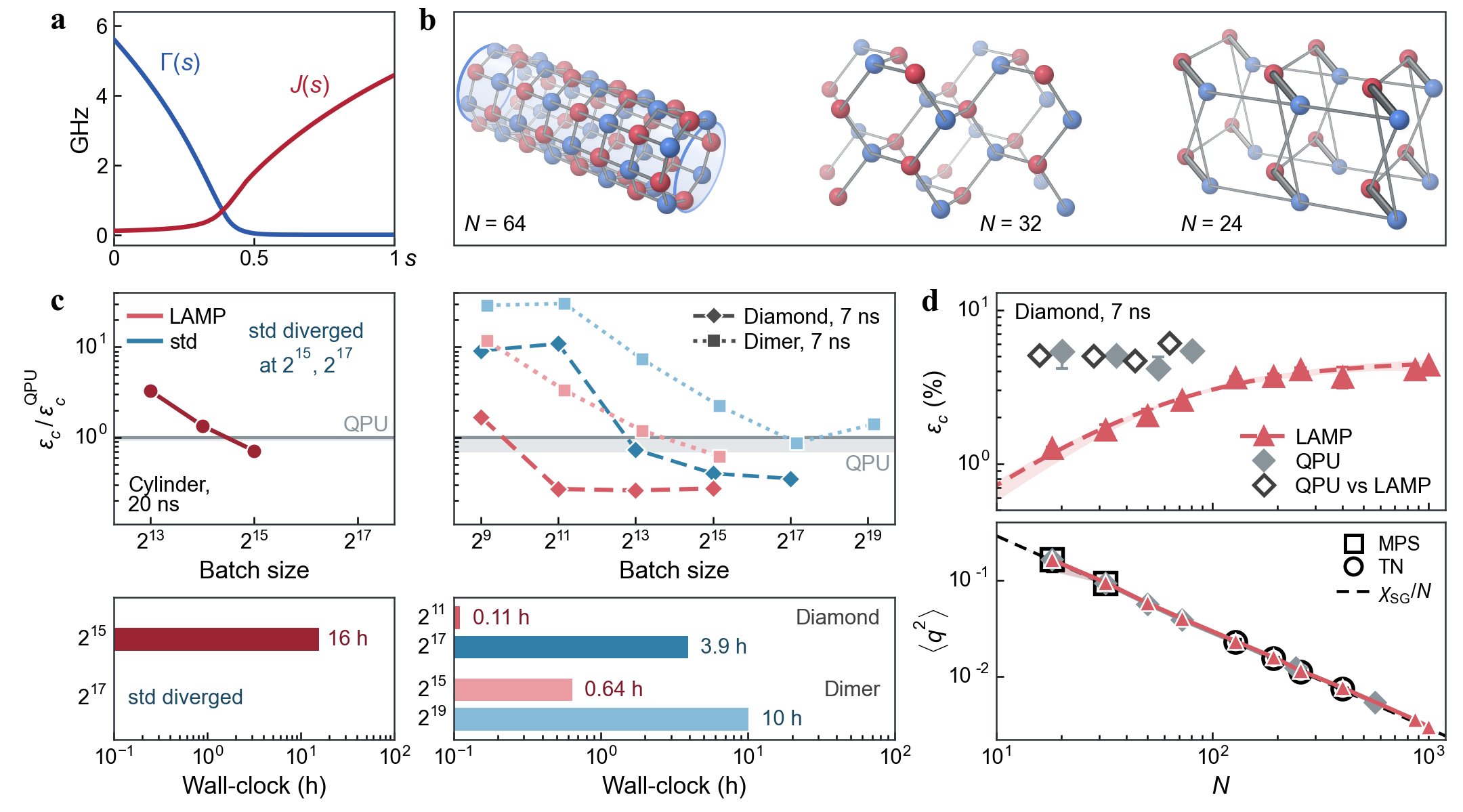}
\caption{\label{fig:anneal}
\textbf{Simulation of beyond-classical quantum-annealing experiments.}
\textbf{a}.~Annealing schedule.
\textbf{b}.~Cylinder, diamond and cubic dimer lattices.
\textbf{c}.~Correlation error at the end of the anneal, normalized by the median annealer error, versus batch size (top) and wall-clock time of one run on a single GPU (bottom).
\textbf{d}.~Correlation error (top) and spin-glass order parameter (bottom) versus system size. In the upper frame, open diamonds give the distance between the correlations of the annealer and of LAMP, and the dashed line is a saturating fit to the LAMP errors. In the lower frame, the dashed line is a fit to the references.
Points give the median over instances with interquartile-range whiskers or bands. In \textbf{c}, the grey line and band give the median and interquartile range of the annealer error. In \textbf{d}, the shaded band around each dashed line gives the uncertainty of the fit.}
\end{figure*}

The sampling gain in Eq.~\eqref{eq:pooled-velocity-bounds} can also offset the cost of smaller time steps. For a given bias bound, a single-batch solve needs the same $B$ as $dt$ decreases, so its sampling cost per unit time grows as $1/dt$. For LAMP, smaller steps fit more batches inside a fixed short window. When $dt\ll\tau$, each evaluation can use proportionally fewer fresh configurations while keeping $B K_{\rm eff}$ fixed, so the sampling cost per unit time stays roughly constant. Small-size biclique tests support this: refining the step and the batch together leaves the LAMP error unchanged, whereas the standard t-VMC error grows (see Methods, Table~\ref{tab:dtwindow}). This saving matters when large energy scales force small steps~\cite{hairer1996solving,lubich2008quantum} or sampling noise further restricts stability~\cite{hofmann2022role,vrcan2025instability}. Larger systems can require smaller time steps~\cite{wiersema}, as we observe in the biclique anneals. Pooling is also particularly valuable when the parameter count approaches the batch size affordable at each evaluation~\cite{marchenko1967distribution,vershynin2018high} (Supplementary Information Sec.~S9).

\paragraph*{\normalfont\bfseries Annealing dynamics of the beyond-classical spin-glass benchmarks.}

Building on this mechanism, we apply LAMP to the annealing experiments~\cite{king2025beyond}, where quantum annealers generated spin-glass dynamics claimed to exceed the capabilities of classical simulation. Annealing a frustrated spin glass through its quantum phase transition builds up entanglement across the lattice and requires coherent evolution through the critical region, a stringent test of real-time neural-network simulation. We compare standard t-VMC and LAMP with an identical network, sampler, integrator, annealing schedule and batch size. 

The Hamiltonian is
\begin{equation}
H(s)=2\pi\Big[-\Gamma(s)\sum_i \sigma^x_i+J(s)\sum_{i<j}J_{ij}\,\sigma^z_i\sigma^z_j\Big],\quad s=t/t_a ,
\label{eq:anneal_ham}
\end{equation}
where $\Gamma(s)$ and $J(s)$ define the annealing schedule of the original experiments~\cite{king2025beyond}, shown in Fig.~\ref{fig:anneal}\textbf{a}, $J_{ij}$ are the couplings and $t_a$ is the anneal time. The evolution starts from an approximate ground state of $H(0)$.

As shown in Fig.~\ref{fig:anneal}\textbf{c}, standard t-VMC diverges in every run on the $8\times8$ cylinder with a 20-ns anneal, even with larger batches. With a batch of $2^{15}$, LAMP completes the same anneal with a correlation error of $4.3\%$, below the $6.1\%$ of the quantum annealer. Pooling therefore turns a long anneal that standard t-VMC cannot complete into one that a neural network tracks more closely than the hardware.

Furthermore, the advantage persists in three dimensions, where tensor-network simulations become increasingly costly~\cite{schuch2008entropy,king2025beyond}. On the diamond and dimer lattices, LAMP reaches a small fraction of the annealer error with a modest batch, an accuracy that standard t-VMC does not attain even with batches and run times more than an order of magnitude larger. Time-dependent variational Monte Carlo simulations of the same instances have followed all three anneals~\cite{wiersema}, and LAMP lowers the errors further (see Methods).

% The improvement extends from the aggregate error to the individual correlations. On the diamond lattice, the median deviation of LAMP from the reference is five times smaller than that of the annealer and six times smaller than that of standard t-VMC.

\begin{figure*}[t]
\centering
\includegraphics[width=\textwidth]{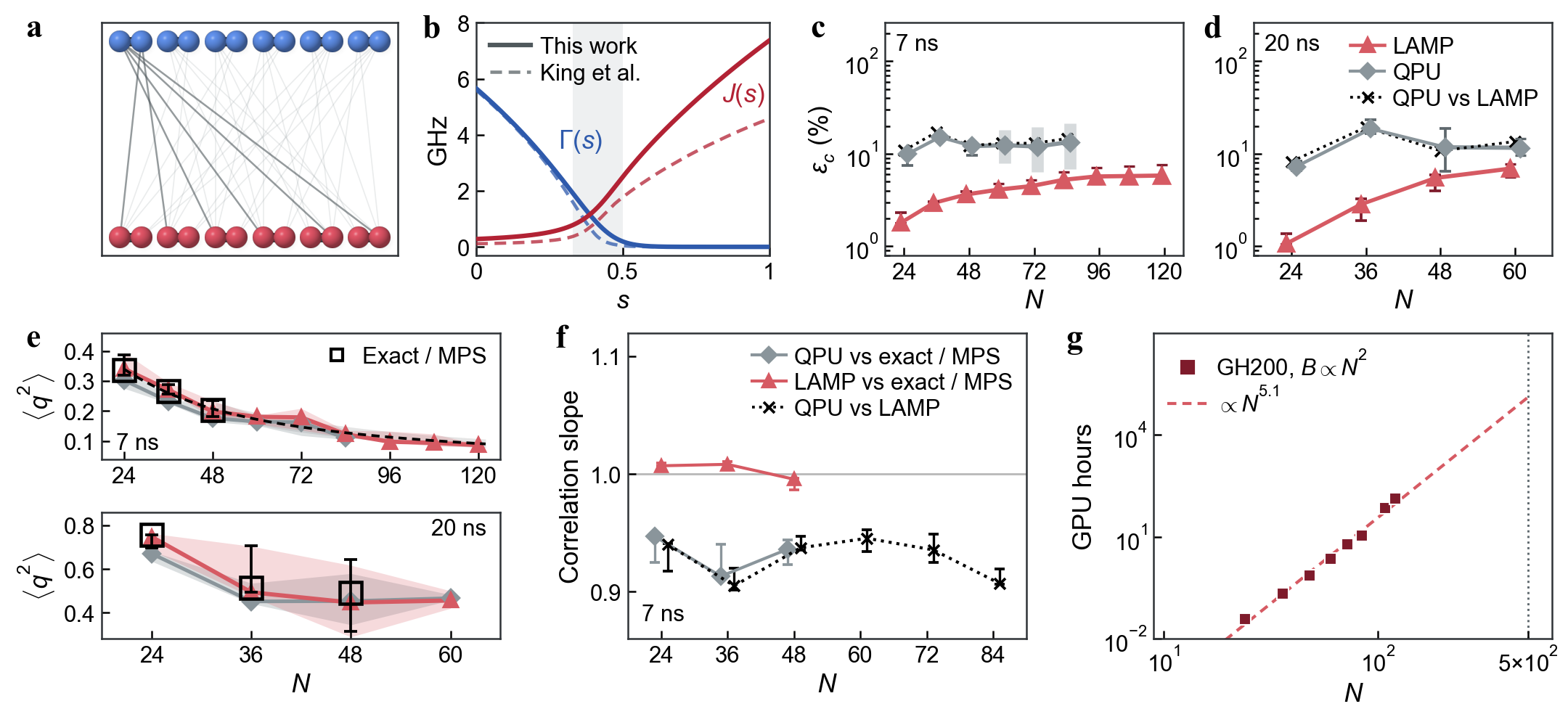}
\caption{\label{fig:scaling}\textbf{Annealing of biclique spin glasses on Advantage2\_system1 versus system size.}
\textbf{a}.~Biclique geometry for $N=24$.
\textbf{b}.~Annealing schedules of this work and of Fig.~\ref{fig:anneal}\textbf{a}.
\textbf{c},~\textbf{d}.~Correlation error at the end of the anneal.
\textbf{e}.~Spin-glass order parameter.
\textbf{f}.~Slopes of the correlations.
\textbf{g}.~GPU hours per instance.
Points give the median over instances with interquartile-range whiskers or bands. References are exact for $N=24$ and matrix-product states for $N=36$ and 48, and errors at larger $N$ are estimated from the TDVP residual of each run. Grey bars in \textbf{c} give the corresponding interval of the annealer error. In the upper frame of \textbf{e}, the dashed line and grey band extend the references to larger sizes.}
\end{figure*}

\begin{figure*}[t]
\centering
\includegraphics[width=\textwidth]{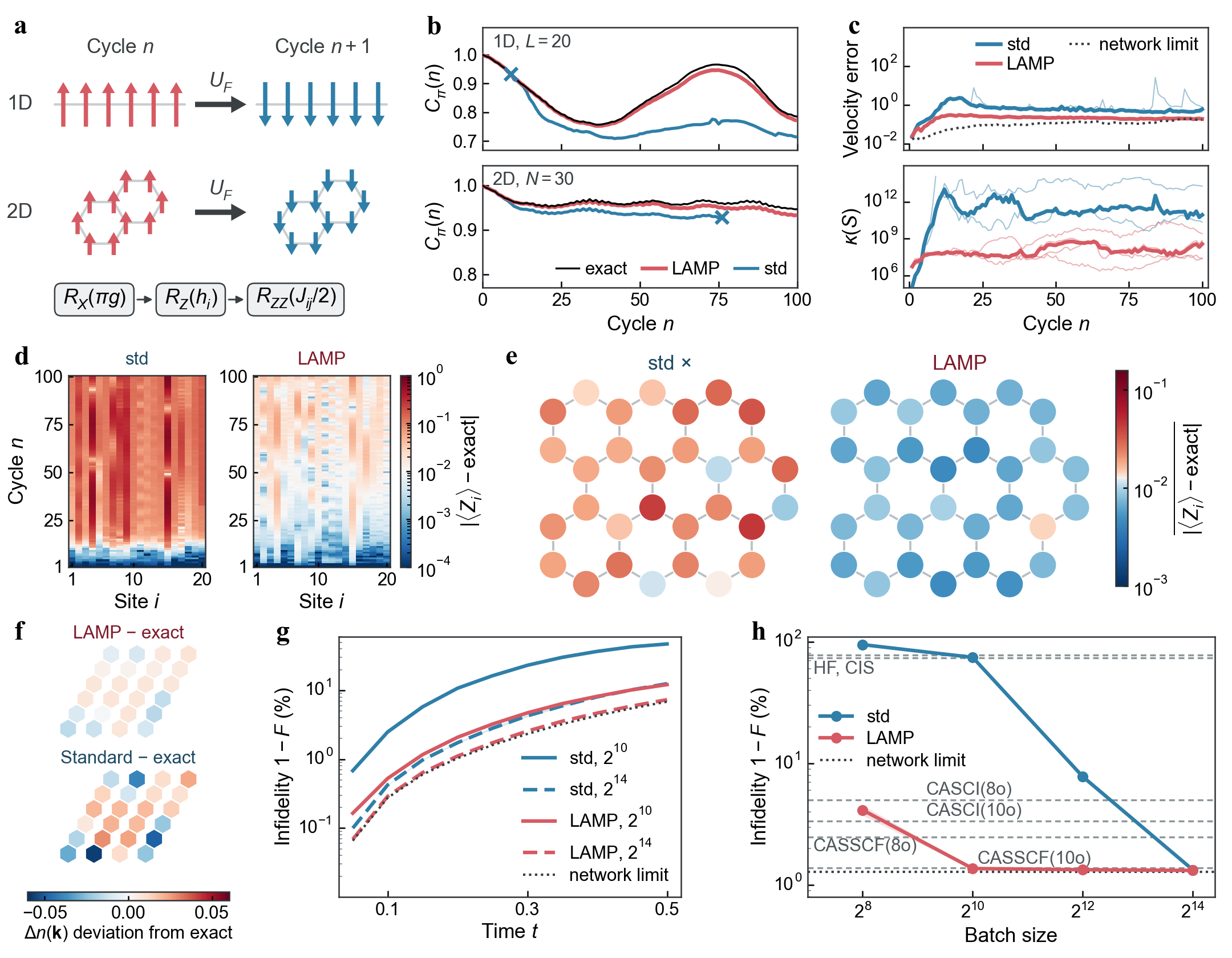}
\caption{\label{fig:trad}\textbf{Discrete time crystals, mechanism and other dynamics.}
\textbf{a}.~Floquet drive on the chain and the honeycomb lattice.
\textbf{b}.~Stroboscopic order parameter $C_\pi(n)=N^{-1}\sum_i s_i\langle Z_i\rangle$ in the toggling frame.
\textbf{c}.~Velocity error (top) and condition number of the geometric tensor (bottom) along the trajectories on the chain.
\textbf{d}.~Error of the local magnetization on the chain.
\textbf{e}.~Time-averaged error of the local magnetization on the honeycomb lattice.
\textbf{f}.~Deviations of the momentum occupations from the exact ones after a quench of moir\'e MoTe$_2$ on a $4\times6$ momentum cluster, in which a layer potential $D=40$~meV is switched on, at $t=0.4\,\hbar/\mathrm{meV}$ with $2^{10}$ samples.
\textbf{g}.~Infidelity during the quench.
\textbf{h}.~Time-averaged infidelity of field-driven N$_2$ (cc-pVDZ, 12 orbitals) versus batch size.
Lines are medians over random seeds, and thin lines in \textbf{c} are individual runs. Crosses mark the divergence of a standard run. The network limit is the same ansatz evolved with exact moments.}
\end{figure*}

Previous neural-network simulations of these anneals have reached $N=128$~\cite{mauron2025challenging}, and Fig.~\ref{fig:anneal}\textbf{d} follows the diamond lattice to $N=1000$. Where matrix-product-state references exist, LAMP is as accurate as tensor networks and its error is less than a third of the annealer's, and the annealer deviates from LAMP by as much as from the references. At larger sizes, LAMP and the loop-corrected tensor networks~\cite{tindall2026dynamics} cross-validate each other to within $5\%$ up to $N=864$. For $N=567$, the largest lattice of the experiments, the fitted error stays below $5\%$. 

The lower frame of Fig.~\ref{fig:anneal}\textbf{d} shows that the spin-glass order parameter of LAMP agrees with the references, with $\chi_{\rm SG}=N\langle q^2\rangle$ near 2.9, as expected when the correlation volume freezes during the anneal~\cite{kibble1976topology,zurek1985cosmological,zurek2005dynamics,dziarmaga2005dynamics}. LAMP complements the loop-corrected tensor networks~\cite{tindall2026dynamics}, which contract each correlator separately: a single run yields the complete correlation matrix from samples of the neural quantum state (see Methods).

\paragraph*{\normalfont\bfseries Scaling of the annealing dynamics in highly entangled bicliques.}

The benchmarks above have fixed system sizes and short-range couplings. However, when each spin couples to many distant spins, entanglement grows with the volume of the system~\cite{eisert2010area,king2025beyond}. The experiments~\cite{king2025beyond} singled out one such system, the biclique of Fig.~\ref{fig:scaling}\textbf{a}, in which spins are paired into ferromagnetic dimers and every dimer of one layer couples to every dimer of the other. Its anneals have been described as intractable for tensor networks~\cite{king2025comment}. To follow the error as the system grows, we annealed biclique spin glasses of increasing size on Advantage2\_system1 and simulated each anneal with the schedule of this processor. $N=84$ is the largest biclique we embedded with one qubit per spin. As shown in Fig.~\ref{fig:scaling}\textbf{b}, $\Gamma$ and $J$ cross at the same point as in Fig.~\ref{fig:anneal}\textbf{a}, but at an energy 1.7 times larger, and the final correlations are stronger.

Wherever a reference exists, LAMP is more accurate than the annealer. As Fig.~\ref{fig:scaling}\textbf{c} and \textbf{d} show, its error stays well below that of the annealer at both anneal times, and it is lower on every instance. The same holds on the schedule and published annealer data of the original experiments~\cite{king2025beyond}, on every instance at $N=24$ and in the median at $N=36$.

We take three diagnostics from the runs themselves to extend the comparison beyond $N=48$. First, the dotted line in Fig.~\ref{fig:scaling}\textbf{c} shows that the correlations of the annealer and of LAMP on the same instance differ from $N=60$ to 84 by as much as the annealer error at the sizes with a reference. Second, Fig.~\ref{fig:scaling}\textbf{f} shows that against the references the correlations of LAMP have unit slope, whereas those of the annealer are uniformly reduced, and the annealer shows the same reduction against LAMP up to $N=84$. The difference at large sizes thus carries the signature of the annealer's own error. Third, the TDVP residual accumulated along each run~\cite{schmitt2020quantum}, whose linear relation to the error was identified by Mauron and Carleo~\cite{mauron2025challenging}, gives the errors of LAMP beyond $N=48$ in Fig.~\ref{fig:scaling}\textbf{c} and \textbf{d} once calibrated at the sizes with a reference. These estimates keep LAMP well below the annealer up to $N=84$, where LAMP reaches $5.2\%$ against an estimated $13.4\%$ for the annealer.

Beyond the largest biclique the annealer can embed, the same estimate gives LAMP an error of about $6\%$ at $N=120$, and the upper frame of Fig.~\ref{fig:scaling}\textbf{e} shows that its order parameter tracks the large-$N$ trend of the references, as expected from the freezing of the correlation volume~\cite{kibble1976topology,zurek1985cosmological}. Fig.~\ref{fig:scaling}\textbf{g} shows that the cost grows as $N^{5.1}$, in line with a closed form in which pooling enlarges the effective batch by $K_{\rm eff}$ (see Methods). A densely connected spin glass with volume-law entanglement is thus simulated at polynomial cost, and at every size of the experiments the simulation is more accurate than the hardware. Extrapolated with this scaling, a biclique of 500 spins costs about $10^5$ GPU hours, so bicliques beyond the embedding limit of the annealer remain affordable for classical simulation.

\paragraph*{\normalfont\bfseries Periodic driving dynamics and the underlying mechanism.}

Annealing carries the system once through a quantum phase transition. In contrast, periodic driving poses a different challenge. In a discrete time crystal~\cite{else2016floquet}, a periodic drive flips all spins once per period, so the magnetization returns to its initial value only after two periods. Interactions and disorder make this period doubling robust to imperfect flips~\cite{mi2022time}. Following it requires thousands of integration steps whose errors must not accumulate. We simulate the same drive on a chain and on the honeycomb lattice of a recent experiment that prolonged time-crystalline memory by local error correction~\cite{fauseweh2026local}, as sketched in Fig.~\ref{fig:trad}\textbf{a}. Fig.~\ref{fig:trad}\textbf{b} shows that LAMP follows the period-doubled order parameter over the whole drive in both geometries, whereas standard t-VMC soon falls below the exact curve and some individual runs diverge. The driven state concentrates much of its weight on a few configurations, so a single batch samples the weak directions of the geometric tensor poorly, whereas pooling resolves them, as illustrated in Fig.~\ref{fig:lamp}\textbf{b}. Fig.~\ref{fig:trad}\textbf{c} shows that on the chain the velocity of standard t-VMC deviates several times more than that of LAMP from the velocity obtained with exact moments, and that its trajectory moves into regions where the tensor is far more ill-conditioned. Fig.~\ref{fig:trad}\textbf{d} resolves the resulting error of the local magnetization site by site, which on the chain is an order of magnitude smaller for LAMP on average, and Fig.~\ref{fig:trad}\textbf{e} shows that LAMP lowers the time-averaged error on every site of the honeycomb lattice.

\paragraph*{\normalfont\bfseries Broader applicability to fermions and molecules.}
The same estimator carries over unchanged to interacting fermions and molecules (see Methods). Twisted bilayer MoTe$_2$ has emerged as a leading platform for fractional Chern insulators~\cite{cai2023signatures,wang2024fractional}, in which interacting electrons partially fill a topological moir\'e band. We quench the electrons in its topmost band by suddenly switching on a layer potential. The projected Coulomb interaction scatters electrons between all momenta of the band, and following the resulting correlations requires an expressive network whose dynamics is particularly sensitive to sampling noise. Fig.~\ref{fig:trad}\textbf{f} shows that with the same batch size, standard t-VMC distorts the momentum occupations, whereas LAMP keeps them close to exact propagation. Fig.~\ref{fig:trad}\textbf{g} shows that with the smaller batch, LAMP is as accurate as standard t-VMC with the larger one. Molecules in intense laser fields pose a central problem of real-time electronic structure, and neural networks have recently opened a route to electron dynamics in continuous space~\cite{nys2024abinitio,fu2026towards}. Specifically, in N$_2$ with its triple bond stretched and driven by an oscillating electric field, several electronic configurations carry comparable weight, so the dynamics requires a multi-configurational description beyond mean-field and single excitations. Fig.~\ref{fig:trad}\textbf{h} shows that at a batch size where standard t-VMC is no more accurate than time-dependent Hartree--Fock, LAMP matches complete-active-space self-consistent-field dynamics~\cite{sato2013time} and comes close to the network limit. In both systems, as in the spin-glass anneals, LAMP attains the accuracy of standard t-VMC with an order of magnitude fewer samples.

\paragraph*{\normalfont\bfseries Discussion.}

Real-time variational dynamics has been limited by the stochastic solve at every step. Sampling errors in the geometric tensor bias the velocity, and this bias accumulates over thousands of steps, so that long evolutions drift from the exact dynamics or diverge. Here LAMP removes this bottleneck by pooling the geometric tensor and force across time and correcting the resulting delay. With the same network and the same number of fresh samples per step, it follows long anneals, periodic drives and quenches of electrons in materials and molecules that single-batch estimates cannot.

The diagnostics identify the origin of these improvements. A single batch resolves the weak directions of the geometric tensor poorly, and the resulting inverse bias does not decrease with the time step. Pooling over a window of fixed physical length resolves these directions, so the sampling cost per unit time stays fixed as the step is refined.

These results directly reflect the comparison between classical and quantum simulation. Demonstrations of beyond-classical computation rest on the premise that the cost of classical simulation becomes prohibitive as entanglement grows~\cite{feynman1982simulating,harrow2017quantum,preskill2018quantum,arute2019quantum,kim2023evidence,king2025beyond}. For lattices with short-range couplings this premise has been tested with tensor networks~\cite{tindall2026dynamics}, and LAMP and tensor networks cross-validate each other on three-dimensional lattices, with LAMP adding complete correlation matrices at modest cost. Moreover, on densely connected spin glasses, which carry volume-law entanglement, LAMP is more accurate than the annealer on every instance of our experiments that has a reference. It follows the processor up to the largest experimental size and extends beyond it at polynomial cost. Classical simulation therefore remains feasible in the highly entangled regime. This sets a quantitative accuracy target for future quantum hardware.

More broadly, these results raise the velocity estimator from a numerical implementation choice to a component of variational dynamics. It acts on the statistics of the linear solve and therefore combines with advances in network architectures, integrators and regularization. The same construction applies wherever a variational evolution repeatedly inverts a sampled metric that changes smoothly across steps, including imaginary-time evolution, open-system dynamics and variational algorithms on quantum hardware. As neural architectures and quantum processors both scale up, time-pooled estimators provide classical references for quantum simulation and open the long-time dynamics of correlated matter and molecules to neural-network methods.

\paragraph*{\normalfont\bfseries Methods.}
\paragraph*{\normalfont\itshape Batch estimators for the velocity solve.}
Let $\hat S$ and $\hat F$ be the unbiased sample covariances of a batch of $B$ configurations, and write $D=\hat S-S$ for the tensor error and $\rho=-\mathrm{i}(\hat F-F)-Dv$ for the residual in the velocity equation. The single-batch velocity $\hat v=-\mathrm{i}(\hat S+\epsilon I)^{-1}\hat F$ then satisfies $\hat v-v=(\hat S+\epsilon I)^{-1}\rho$. Each estimated tensor is positive semidefinite, so the shifted inverse has operator norm at most $1/\epsilon$. Suppose $\mathbb E\|D\|_F^2\leq\sigma_S^2/B$ and $\mathbb E\|\rho\|^2\leq\sigma_\rho^2/B$, where $\|D\|_F^2=\sum_{ij}|D_{ij}|^2$ and $\sigma_S,\sigma_\rho$ are independent of batch size and pooling weights. Then $C_{\rm rms}=\sigma_\rho/\epsilon$ and $C=\sigma_S\sigma_\rho/\epsilon^2$ satisfy Eq.~\eqref{eq:pooled-velocity-bounds} (see Supplementary Information, Theorem~S3.1).

For the corrected velocity $d$ on a prescribed smooth trajectory, the short-window root-mean-square error after startup is bounded by the sum of a lag term of order $\tau^2$ and a sampling term of order $(B K_{\rm eff})^{-1/2}$ at fixed $0<\beta<1$, with uniform moment bounds along the path (see Supplementary Information Sec.~S4). Pooling $\bar u$ once more with the same weights gives $\bar{\bar u}$ and the second-order correction $d=3u-3\bar u+\bar{\bar u}$, used for the diamond lattices of Fig.~\ref{fig:anneal}\textbf{d}; Supplementary Information Sec.~S4 derives its lag.

Algorithm~\ref{alg:lamp} summarizes one LAMP time step. Its $v_1$ and $\bar v/w_v$ are the velocities $u$ and $\bar u$ used above, and setting $\beta=1$ recovers standard t-VMC.

\begin{algorithm}[H]
\caption{LAMP time step (midpoint integrator)}\label{alg:lamp}
\begin{algorithmic}[1]
\Require parameters $\theta$, step $\Delta t$, batch size $B$, pooling rate $\beta\in(0,1]$, regularizer $\varepsilon$
\State pooled state $\bar S, \bar F, w, \bar v, w_v$ \Comment{initialized to zero, carried across steps}
\Function{Velocity}{$\theta$}
  \State draw $x_1,\dots,x_B \sim |\psi_\theta(x)|^2$ (Markov chain)
  \State $S \gets \mathrm{Cov}(O^*,O)$,\quad $F \gets \mathrm{Cov}(O^*,E_\mathrm{loc})$ \Comment{current-batch moments}
  \State $\bar S \gets (1-\beta)\bar S+\beta S$,\quad $\bar F \gets (1-\beta)\bar F+\beta F$,\quad $w \gets (1-\beta)w+\beta$
  \State $v_1 \gets -i\,(\bar S/w+\varepsilon I)^{-1}\,\bar F/w$ \Comment{solve with pooled moments}
  \State $\bar v \gets (1-\beta)\bar v+\beta v_1$,\quad $w_v \gets (1-\beta)w_v+\beta$
  \State \Return $2v_1-\bar v/w_v$ \Comment{lag correction}
\EndFunction
\State $\theta_\mathrm{mid} \gets \theta+\tfrac{\Delta t}{2}\,\textsc{Velocity}(\theta)$
\State $\theta \gets \theta+\Delta t\,\textsc{Velocity}(\theta_\mathrm{mid})$
\end{algorithmic}
\end{algorithm}

\paragraph*{\normalfont\itshape Variational states.}
All spin systems use a restricted Boltzmann machine with a pair Jastrow factor,
\begin{equation}
\begin{aligned}
\log\psi_\theta(x)={}&\sum_i a_i x_i+\sum_{i<j}v_{ij}x_ix_j\\
&+\sum_{h=1}^{\alpha N}\log\cosh\Big(b_h+\sum_i W_{hi}x_i\Big),
\end{aligned}
\label{eq:ansatz}
\end{equation}
where $x_i=\pm1$ and all parameters $\theta=(a,b,W,v)$ are complex. With hidden-unit density $\alpha=2$ the network has $P=2.5N^2+2.5N$ parameters. For MoTe$_2$ and N$_2$ we use a real-valued multilayer perceptron with two hidden layers, which maps the orbital occupations to $\log|\psi|$ and the phase of $\psi$. For the diamond lattices of Fig.~\ref{fig:anneal}\textbf{d} we use a local form of Eq.~\eqref{eq:ansatz} with $\alpha=2$, in which each hidden unit is centered on a site and couples only to spins within graph distance 2 of it, and Jastrow pairs are restricted to graph distance 4. In addition, the spin systems of Figs.~\ref{fig:scaling} and \ref{fig:trad} use blurred sampling~\cite{wan2026blurred}.

\paragraph*{\normalfont\itshape Annealing benchmarks and references.}
The correlation error compares the correlations $C_{ij}=\langle\sigma^z_i\sigma^z_j\rangle$ at the end of the anneal with a reference $\tilde C_{ij}$,
\begin{equation}
\epsilon_c=\Big[\sum_{i<j}\big(C_{ij}-\tilde C_{ij}\big)^2\Big/\sum_{i<j}\tilde C_{ij}^{\,2}\Big]^{1/2}.
\label{eq:epsc}
\end{equation}
The spin-glass order parameter is $\langle q^2\rangle=\frac{2}{N(N-1)}\sum_{i<j}C_{ij}^2$, as defined in Ref.~\cite{king2025beyond}. For Fig.~\ref{fig:anneal}\textbf{a}--\textbf{c} and for $N\le50$ in \textbf{d}, the instances, the matrix-product-state references and the annealer data are those of the original experiments~\cite{king2025beyond,king2024zenodo}. On the cylinder, diamond and dimer lattices, the time-dependent variational Monte Carlo simulations of Ref.~\cite{wiersema} reach median correlation errors of $6.1\%$, $4.2\%$ and $4.1\%$, and LAMP reaches $4.3\%$, $1.4\%$ and $1.2\%$. For $N\ge128$ in Fig.~\ref{fig:anneal}\textbf{d}, the references are the loop-corrected tensor networks of Ref.~\cite{tindall2026dynamics}, compared at $s=0.6$, where that evolution ends. The correlations of LAMP stop changing before this point, and its order parameters at $s=0.6$ and $s=1$ agree. For Fig.~\ref{fig:scaling}, the annealer data come from the Advantage2\_system1 processor~\cite{dwave2026advantage2}, and the references are exact state-vector evolution for $N=24$ and matrix-product states~\cite{schollwock2011density} extrapolated in the truncation error for $N=36$ and 48.

\paragraph*{\normalfont\itshape Sample requirement and cost.}
Each evaluation estimates a $P\times P$ tensor from $B$ configurations, where $P$ is the parameter count. For independent sub-Gaussian samples with a controlled sub-Gaussian norm and $B$ large relative to $P$, the relative covariance error in operator norm is bounded at order $\sqrt{P/B}$~\cite{vershynin2018high}. An isotropic sample-covariance model illustrates how the lower spectral edge can approach zero as $P/B$ grows~\cite{marchenko1967distribution}. The inverse is sensitive to errors in weak directions~\cite{hofmann2022role}. Motivated by the fixed-state reduction of moment fluctuations (see Supplementary Information Sec.~S9.1), we model the final correlation error as
\begin{equation}
\epsilon_c\simeq A\left(\frac{P}{K_{\rm eff}B}\right)^{\gamma}.
\label{eq:eB}
\end{equation}
At fixed $B=2^{15}$ and $\beta=0.3$, the biclique errors at $N=24$, 36 and 48 in Fig.~\ref{fig:scaling}\textbf{c} give $\gamma=0.52$, close to the statistical value $1/2$. A batch proportional to $P$ then keeps the error fixed. Per evaluation, sampling and local energies cost $\propto BN^2$, the tensor $\propto BP^2$ and the solve $\propto P^3$. An anneal of $n_t$ evaluations at a target error $\epsilon_c$ then costs (see Supplementary Information Sec.~S9.2)
\begin{equation}
C\simeq n_t\Big[\big(c_1N^2+c_2P^2\big)\frac{P}{K_{\rm eff}}\Big(\frac{A}{\epsilon_c}\Big)^{1/\gamma}+c_3P^3\Big].
\label{eq:cost}
\end{equation}
Here $c_1,c_2,c_3$ are the corresponding cost coefficients. We hold $n_t$, the pooling rate and the target error fixed as $N$ grows. With $P\propto N^2$ the cost grows as $N^4$ where sampling dominates and approaches $N^6$ at large $N$. The measured GH200 hours of Fig.~\ref{fig:scaling}\textbf{g} follow $N^{5.1}$, between these limits. At $N=500$ the two extrapolations give $1\times10^5$ and $6\times10^5$ GPU hours (see Supplementary Information Sec.~S9.2). The saving over standard t-VMC in Fig.~\ref{fig:anneal} exceeds the variance factor $K_{\rm eff}$. Supplementary Information Sec.~S9.3 relates this saving to the statistics of the solve and the errors accumulated along the trajectory. For the complete correlation matrix of an $N=256$ diamond instance, LAMP takes about 29 GH200 hours. The loop-corrected tensor networks~\cite{tindall2026dynamics} take about 440 GPU hours for all 32{,}640 pairs, estimated from the times reported there, in addition to 2.6 CPU hours of time evolution. GPU hours in Fig.~\ref{fig:scaling}\textbf{g} are rescaled linearly in $B$ to a batch growing as $N^2$.

\paragraph*{\normalfont\itshape Time-step refinement at fixed window.}
Table~\ref{tab:dtwindow} refines the time step of the biclique anneals at $N=16$--24 by a factor $f$ while holding the pooling window and the number of samples per unit time fixed, with $\beta=0.3f$ and batch $B_1f$. The LAMP error stays nearly unchanged, whereas the standard t-VMC error grows.

\begin{table*}[t]
\begin{ruledtabular}
\begin{tabular}{lllccccc}
$N$ & method & $B_1$ & $f=2$ & $f=1$ & $f=1/2$ & $f=1/4$ & $f=1/8$\\
\hline
16 & LAMP & $2^{13}$ & 2.67 & 1.45 & 1.13 & 1.33 & 1.67\\
   & LAMP & $2^{14}$ & 3.55 & 1.04 & 1.79 & 0.90 & 2.01\\
   & LAMP & $2^{15}$ & 1.68 & 0.78 & 1.19 & 1.44 & 1.08\\
   & LAMP & $2^{16}$ & 1.82 & 1.53 & 1.44 & 2.78 & 1.56\\
   & standard & $2^{14}$ & $>100$ & 12.2 & 12.8 & 21.0 & 36.8\\
   & standard & $2^{15}$ & $>100$ (2) & 4.44 & 6.74 & 14.9 (1) & 20.6\\
   & standard & $2^{16}$ & $>100$ (1) & 4.53 & 4.77 & 6.83 & 14.0\\
   & standard & $2^{17}$ & $>100$ & 3.02 & 2.80 & 3.33 & 7.13\\
\hline
20 & LAMP & $2^{13}$ & 4.09 & 2.33 & 1.96 & 1.86 & 2.34\\
   & LAMP & $2^{14}$ & 3.79 & 1.60 & 1.64 & 2.20 & 2.23\\
   & LAMP & $2^{15}$ & 2.95 & 1.50 & 1.84 & 1.45 & 1.46\\
   & LAMP & $2^{16}$ & 2.80 & 1.76 & 2.66 & 1.87 & 2.19\\
   & standard & $2^{14}$ & $>100$ (2) & 13.1 & 16.3 & 28.2 & 31.8\\
   & standard & $2^{15}$ & $>100$ (2) & 7.39 & 11.1 & 16.3 & 22.7\\
   & standard & $2^{16}$ & div.\ (3) & 4.12 & 6.27 & 9.11 & 14.3\\
   & standard & $2^{17}$ & $>100$ (1) & 3.46 & 3.60 & 4.63 & 8.84\\
\hline
24 & LAMP & $2^{13}$ & 7.14 & 3.34 & 2.93 & 2.71 & 2.54\\
   & LAMP & $2^{14}$ & 4.39 & 1.90 & 1.87 & 2.26 & 2.35\\
   & LAMP & $2^{15}$ & 2.82 & 1.79 & 2.13 & 1.88 & 2.11\\
   & LAMP & $2^{16}$ & 3.16 & 2.40 & 2.48 & 2.91 & 2.61\\
   & standard & $2^{14}$ & $>100$ (1) & 22.5 & 22.6 & 31.2 & 38.6\\
   & standard & $2^{15}$ & div.\ (3) & 10.2 & 15.4 & 19.4 & 28.8\\
   & standard & $2^{16}$ & $>100$ (1) & 3.57 & 8.40 & 9.80 & 17.8\\
   & standard & $2^{17}$ & div.\ (4) & 4.80 & 4.18 (1) & 5.37 & 10.9\\
\end{tabular}
\end{ruledtabular}
\caption{\label{tab:dtwindow}Correlation error $\epsilon_c$ (\%) at the end of the 7~ns biclique anneal for time steps of length $f\times4.3$~ps at a fixed number of samples per unit time. Medians over five instances, with exact evolution as the reference. Parentheses give the number of divergent runs out of five, and div.\ marks cells in which at least three runs diverge.}
\end{table*}

\paragraph*{\normalfont\itshape Size-resolved diagnostics.}
The correlation distance $d$ between the annealer and LAMP is Eq.~\eqref{eq:epsc} with LAMP as the reference. The slope of a data set $A$ against a data set $B$ is the least-squares slope through the origin, $\sum_{i<j}C^A_{ij}C^B_{ij}/\sum_{i<j}(C^B_{ij})^2$. The TDVP residual~\cite{schmitt2020quantum}
\begin{equation}
r^2=1+\frac{\dot\theta^\dagger S\dot\theta-2\,\mathrm{Im}(\dot\theta^\dagger F)}{\mathrm{Var}(E)},
\label{eq:r2}
\end{equation}
with $\mathrm{Var}(E)$ the energy variance of the variational state, measures the part of the exact time derivative that the update leaves out. Its integral over the anneal, $R^2=\int r^2\,dt$, was found to grow linearly with the error on average over instances~\cite{mauron2025challenging}. We extend this relation to individual runs, $\epsilon_{\rm L}=K(N)\,R^2$, with $K(N)$ fitted for each anneal time to the instances that have a reference. Because $d$ is normalized by $\|C_{\rm L}\|$ and the errors by the reference norm, the triangle inequality gives $|\epsilon_{\rm Q}-r_Cd|\le\epsilon_{\rm L}$ for the annealer error $\epsilon_{\rm Q}$, with $r_C=\|C_{\rm L}\|/\|\tilde C\|$ between $1-\epsilon_{\rm L}$ and $1+\epsilon_{\rm L}$. The annealer error thus lies in $[(1-\epsilon_{\rm L})d-\epsilon_{\rm L},\,(1+\epsilon_{\rm L})d+\epsilon_{\rm L}]$, the grey bars in Fig.~\ref{fig:scaling}\textbf{c}. If the errors of the annealer and of LAMP are orthogonal, $\epsilon_{\rm Q}=(r_C^2d^2-\epsilon_{\rm L}^2)^{1/2}\simeq(d^2-\epsilon_{\rm L}^2)^{1/2}$, which we use as the central value. Fig.~\ref{fig:scaling}\textbf{f} supports this condition: the annealer error is a uniform reduction of the correlations, whereas LAMP has unit slope. At the sizes with a reference, $r_C$ lies within $2\%$ of unity, the central value exceeds the true annealer error by $9\%$ in the median, and the interval contains it in 14 of 15 instances. In the upper frame of Fig.~\ref{fig:scaling}\textbf{e}, the references are extrapolated to larger sizes as $N\langle q^2\rangle=\chi_\infty+b/N$. For the diamond lattice in Fig.~\ref{fig:anneal}\textbf{d}, $K$ is fitted at $N=18$ and 32 and applied at $N=50$, 72, 864 and 1000, where the annealer error is estimated by the same central value.

\paragraph*{\normalfont\itshape Finite-size fits.}
The fit of the correlation error in the upper frame of Fig.~\ref{fig:anneal}\textbf{d} uses all LAMP errors shown, from the references at $N=18$ and 32, the integrated residual at $N=50$, 72, 864 and 1000 and the tensor-network results~\cite{tindall2026dynamics} at $N\ge128$. Taking each pair sum in $\epsilon_c^2$ to grow linearly with $N$ up to a bounded correction gives $\epsilon_c$ a constant large-$N$ limit with an $O(1/N)$ correction. We therefore fit $\epsilon_c(N)=\epsilon_\infty N/(N+N_0)$ by least squares over the instances, which gives $\epsilon_\infty=4.70\%$ and $N_0=55.0$, with root-mean-square residuals of 0.57 percentage points over the instances and 0.24 over the medians. A form linear in $\ln N$ leaves a similar residual, 0.60, but grows without bound. At $N=567$, the largest diamond lattice of the annealing experiments~\cite{king2025beyond}, the fit gives $4.28\%$. The band is the union of the 16--84\% range of an instance bootstrap and the spread between this form and $\epsilon_\infty(1-e^{-N/N_0})$, which describes the data equally well with $\epsilon_\infty=4.04\%$. At 7~ns the correlation length stays finite, so $\chi_{\rm SG}=N\langle q^2\rangle$ approaches a constant and $\langle q^2\rangle=\chi_{\rm SG}/N$. We fit this form, shown in the lower frame of Fig.~\ref{fig:anneal}\textbf{d}, by least squares in $\ln\langle q^2\rangle$ to the reference instances, the matrix-product states at $N=18$ and 32 and the all-pair equivalents of the tensor-network results at $N\ge128$, and obtain $\chi_{\rm SG}=2.88$, with a 16--84\% range of 2.83--2.92 from a bootstrap over the instances of each size. With a free exponent, $\langle q^2\rangle\propto N^{-p}$ gives $p=0.97\pm0.04$ (95\% interval) for the references, and the medians of LAMP and of the annealer give $p=0.991$ and $0.991$. For LAMP, $N\langle q^2\rangle$ lies between 2.9 and 3.1 at every size.

\paragraph*{\normalfont\itshape Driven systems.}
In each period the Floquet drive applies a global rotation $R_X(\pi g)$ with $g=0.97$, an imperfect global spin flip, followed by random longitudinal fields and random Ising couplings~\cite{mi2022time}, with exact state-vector references. The velocity error is the distance between the sampled velocity and the velocity from exact moments at the same parameters and diagonal shift, in the metric of $S$ and in units of $\sqrt{\mathrm{Var}(E)}$. $\kappa(S)$ is the condition number of $D^{-1/2}(S+\epsilon I)D^{-1/2}$, with $D$ the diagonal of $S$, evaluated with the exact tensor at the parameters of each run. On the chain, the velocity error of standard t-VMC is about three times that of LAMP, and the condition number along its trajectory is about three orders of magnitude larger. On the chain, LAMP also follows the slow dip and recovery of the order parameter, which standard t-VMC misses, and for standard t-VMC the error of the local magnetization spreads over the whole chain early in the drive. On the honeycomb lattice, the time-averaged error of the local magnetization is three times smaller for LAMP.

\paragraph*{\normalfont\itshape Fermions and molecules.}
Both systems are compared with exact propagation in the same many-body space. Fig.~\ref{fig:trad}\textbf{h} compares both methods with time-dependent Hartree--Fock (HF), configuration interaction with single excitations (CIS), and complete-active-space configuration interaction (CASCI) and self-consistent field (CASSCF) dynamics~\cite{sato2013time}. In both systems, LAMP with $2^{10}$ samples reaches the accuracy of standard t-VMC with $2^{14}$. For MoTe$_2$, LAMP with $2^{14}$ samples comes within half a percentage point of the network limit, the accuracy of the same network evolved with exact moments, and for N$_2$, LAMP with $2^{10}$ samples matches CASSCF(10e,10o) and lies within 0.1 percentage points of the network limit. Standard t-VMC reaches this accuracy for N$_2$ only with the largest batch.

\paragraph*{\normalfont\itshape Hardware.}
Wall-clock times in Fig.~\ref{fig:anneal} are measured on a single NVIDIA A100 GPU, and GPU hours in Fig.~\ref{fig:scaling}\textbf{g} on NVIDIA GH200 GPUs.

\paragraph*{\normalfont\bfseries Code availability.}
The code and the configurations of all runs will be made publicly available on Zenodo upon publication.

\paragraph*{\normalfont\bfseries Acknowledgments.}
% Funding, computing resources.
We acknowledge Yubing Qian, Weizhong Fu and Matteo D'Anna for fruitful discussions.
This work was supported by
the National R\&D Program of China (2022YFA1403601, 2024YFA1410500), the National Natural Science Foundation of China (No. 12322402, No. 12274206), the Scientific Research Innovation Capability Support Project for Young Faculty (Grant No. SRICSPYF-ZY2025164), HFNL Self-Deployed Project (Grant No. ZB2602000303), the Natural Science Foundation of Jiangsu Province (No. BK20233001), and the Fundamental Research Funds for the Central Universities (No. KG202501), the Armenian Higher Education and Science Committee under the ARPI Remote Laboratory program Grant No. 24RL-1C024, research projects 21AG-1C024 and 25PostDoc1C003.

% Supplemental Material reference (PRL convention)
% See Supplemental Material at [URL will be inserted by publisher] for derivations, hyper-parameter scans, and all per-seed results.

% Bibliography embedded from output.bbl; no external .bib or .bbl is required.

% =====================================================================
% Supplementary Information (formerly supp.tex)
% =====================================================================
\clearpage
\onecolumngrid
\setcounter{secnumdepth}{2}
\setcounter{tocdepth}{1}
\setcounter{section}{0}
\setcounter{subsection}{0}
\setcounter{equation}{0}
\setcounter{theorem}{0}
\renewcommand{\thesection}{S\arabic{section}}
\renewcommand{\thesubsection}{\thesection.\arabic{subsection}}
\makeatletter
\renewcommand{\p@subsection}{}
\makeatother
\numberwithin{equation}{section}
% Separate hyperlink destinations from those in the main text.
\renewcommand{\theHsection}{supp.\arabic{section}}
\renewcommand{\theHsubsection}{\theHsection.\arabic{subsection}}
\renewcommand{\theHequation}{\theHsection.\arabic{equation}}
\renewcommand{\theHtheorem}{\theHsection.\arabic{theorem}}
\setlength{\emergencystretch}{2em}

\pdfbookmark[0]{Supplementary Information}{supplement}
\begin{center}
{\large Supplementary Information for\par}
\vspace{0.4em}
{\Large\bfseries Accurate and scalable simulation of quantum many-body dynamics by pooling across time\par}
\vspace{0.8em}
{\normalsize Yi-Ran Xue, Chenan Wei, Yuxuan Zhang, Baigeng Wang, Rui Wang\par}
\end{center}
\vspace{0.6em}

Section~\ref{sec:fixed} proves the finite-batch velocity-bias bound quoted in Methods. Sections~\ref{sec:lag} and~\ref{sec:final} treat the lag along a moving state and the accumulation of errors over an evolution. A solvable spin model gives explicit size dependence, and the restricted Boltzmann machine calculation relates pooled tensor fluctuations to the spectrum in Fig.~1b of the main text. Section~\ref{sec:cost} relates the batch size to the number of parameters and gives the cost of an anneal.

\begingroup
\small
\section*{Contents}
\newcommand{\suppcontentsline}[2]{%
  \noindent\hyperref[#1]{\ref*{#1}.\quad #2}\nobreak\dotfill\nobreak\pageref{#1}\par\smallskip}
\suppcontentsline{sec:problem}{Variational dynamics and sampling conventions}
\suppcontentsline{sec:algorithm}{Moment pooling and the midpoint update}
\suppcontentsline{sec:fixed}{Finite-batch velocity bias and mean-square error}
\suppcontentsline{sec:lag}{Lag along a prescribed trajectory}
\suppcontentsline{sec:final}{Error over a finite evolution}
\suppcontentsline{sec:example}{An exactly solvable spin model}
\suppcontentsline{sec:rbm}{Weak tensor directions in a restricted Boltzmann machine}
\suppcontentsline{sec:scope}{Velocity noise, stability and choice of pooling rate}
\suppcontentsline{sec:cost}{Sample requirement and cost}
\endgroup

\section{Variational dynamics and sampling conventions}\label{sec:problem}

Consider a nonzero neural quantum state $|\psi_\theta\rangle=\sum_x\psi_\theta(x)|x\rangle$, where $x$ labels a basis configuration and $\theta=(\theta_1,\ldots,\theta_P)$ contains $P$ complex parameters on which the amplitudes depend holomorphically. Let $H(t)$ be the Hamiltonian at time $t$. In units with $\hbar=1$, the sampling distribution, logarithmic derivatives and local energy are
\begin{equation}
 p_\theta(x)=\frac{|\psi_\theta(x)|^2}{\langle\psi_\theta|\psi_\theta\rangle},\qquad
 O_i(x)=\partial_{\theta_i}\log\psi_\theta(x),\qquad
 E_{\rm loc}(x,t)=\frac{\langle x|H(t)|\psi_\theta\rangle}{\psi_\theta(x)} .
 \label{eq:local}
\end{equation}
The ratios are evaluated on the support of $p_\theta$. For a configuration-dependent quantity $A$, write $\langle A\rangle=\sum_x p_\theta(x)A(x)$ and $\delta A=A-\langle A\rangle$. We use $\E$ for expectation over sampled batches, including the sampling history when a trajectory is random. For a complex scalar $c$, the superscript star in $c^*$ denotes its complex conjugate. Define the column vector $z$ by $z_i=(\delta O_i)^*$ and the centered local energy by $y=\delta E_{\rm loc}$. The quantum geometric tensor (QGT) $S$, force $F$, regularized inverse $R_\epsilon$ and time-dependent variational principle (TDVP) velocity $v$ are
\begin{equation}
 S=\langle zz^\dagger\rangle,\qquad F=\langle zy\rangle,\qquad
 R_\epsilon=(S+\epsilon I)^{-1},\qquad v=-\ii R_\epsilon F .\label{eq:target}
\end{equation}
Thus $S_{ij}=\langle(\delta O_i)^*\delta O_j\rangle$ and $F_i=\langle(\delta O_i)^*\delta E_{\rm loc}\rangle$. Here $\epsilon>0$ is the fixed diagonal shift, $I$ is the identity matrix of the indicated dimension, $\ii^2=-1$, and $\dagger$ denotes conjugate transpose. The subscript star in $\theta_*(t)$ labels the reference trajectory obtained from the exact tensor and force with the same diagonal shift as the sampled dynamics. It solves $\dot\theta_*(t)=v(t,\theta_*(t))$ with the same initial parameters. We write $\norm{x}$ for the Euclidean norm of a vector, $\norm{A}_{\rm op}$ for the induced operator norm of a matrix, and $\norm{A}_F=[\Tr(A^\dagger A)]^{1/2}$ for its Frobenius norm, with $\Tr$ the trace.

At one evaluation, draw a batch of $B\ge2$ independent configurations $x_1,\ldots,x_B$ from $p_\theta$. As in Methods, $\delta_b A=A(x_b)-B^{-1}\sum_{b'=1}^B A(x_{b'})$ denotes centering within this batch. The centered sample arrays have entries
\begin{equation}
 U_{ib}=(\delta_b O_i)^*,\qquad e_b=\delta_b E_{\rm loc}.\label{eq:hat}
\end{equation}
With $U$ of size $P\times B$ and $e$ a column of length $B$, hats denote the tensor, force and velocity estimated from this single batch,
\begin{equation}
 \Sh=\frac{UU^\dagger}{B-1},\qquad \Fh=\frac{Ue}{B-1},\qquad
 \hat v=-\ii(\Sh+\epsilon I)^{-1}\Fh .\label{eq:std}
\end{equation}
The divisor $B-1$ gives $\E\Sh=S$ and $\E\Fh=F$ for independent configurations. Let $D=\Sh-S$ be the tensor error and $\Delta F=\Fh-F$ the force error. Their combination $\rho=-\ii\Delta F-Dv$ is the sample residual in the velocity equation. Subtracting the two regularized solves gives
\begin{equation}
 \hat v-v=(S+\epsilon I+D)^{-1}\rho .\label{eq:exactstd}
\end{equation}
Although $\E D=0$ and $\E\rho=0$, the inverse and $\rho$ depend on the same batch. For one configuration $x$, define $Z(x)=z(x)z(x)^\dagger$, $Y(x)=z(x)y(x)$, $D_x=Z(x)-S$ and $\rho_x=-\ii[Y(x)-F]-D_xv$. At fixed $P$ and shift, with bounded single-configuration contributions, $b_0$ denotes the leading large-$B$ bias coefficient,
\begin{equation}
 \E\hat v-v=\frac{b_0}{B}+O(B^{-2}),\qquad
 b_0=-R_\epsilon\langle D_xR_\epsilon\rho_x\rangle .\label{eq:b0}
\end{equation}
Section~\ref{app:proofs} derives this coefficient and shows how pooling changes it.

\subsection{Centering and conditional sampling}\label{app:sampling}
Using the population means in $z$ and $y$ gives an ordinary sample mean of $(Z,Y)$ whose covariance is exactly its one-configuration covariance divided by $B$. With empirical centering, Eq.~\eqref{eq:std} has the same leading covariance. Expanding the sample-mean terms gives corrections of order $B^{-2}$ at fixed dimension with finite fourth moments. If a calculation divides both empirically centered moments by $B$, they instead equal $(\Sh^{(B)},\Fh^{(B)})=c_B(\Sh,\Fh)$ with $c_B=(B-1)/B$. In particular,
\begin{equation}
 -\ii(\Sh^{(B)}+\epsilon I)^{-1}\Fh^{(B)}
 =-\ii\bigl(\Sh+(\epsilon/c_B)I\bigr)^{-1}\Fh .\label{eq:Bconversion}
\end{equation}
The same identity holds after pooling batches of the same size. It specifies the shift needed when comparing covariance conventions.

In dynamics, let $\mathcal F_{n-1}$ contain the sampling history up to the start of evaluation $n$, including its current time and parameters. Denote the corresponding population moments by $S_n,F_n$. The adaptive convergence result uses the condition
\begin{equation}
 \E\big[(\Sh_n-S_n,\Fh_n-F_n)\mid\mathcal F_{n-1}\big]=0 \label{eq:martingale}
\end{equation}
and uniform conditional second-moment bounds. Persistent Markov sampling can produce conditional bias and correlations across batches. For example, for real, centered errors $X_k$ in a fixed tensor component and deterministic weights $a_k$, the pooled variance includes $2\sum_{k<l}a_ka_l\Cov(X_k,X_l)$ in addition to the weighted single-batch variances. Here $\Cov(X_k,X_l)=\E[X_kX_l]$ for these real, centered errors. Sampling correlations can vary across components and time lags.

\section{Moment pooling and the midpoint update}\label{sec:algorithm}

Number velocity evaluations by $n=0,1,\ldots$. Let $\beta\in(0,1]$ be the pooling rate and put $q=1-\beta$. The two accumulated weights in Algorithm~1 start at zero and have the same update, so $w_v=w$. Their common value after evaluation $n$ obeys $w_n=q w_{n-1}+\beta$ with $w_{-1}=0$, hence $w_n=1-q^{n+1}$. At evaluation $n$, the normalized weight of the batch from $k$ evaluations ago and the weight of the newest batch are
\[
 a_{n,k}=\frac{\beta q^k}{w_n}\quad(0\le k\le n),\qquad \eta_n=a_{n,0}=\frac{\beta}{w_n}.
\]
For either moment $M=S,F$, a bar denotes the exponential moving average (EMA) over evaluations, $\bar M_n=\sum_{k=0}^n a_{n,k}\widehat M_{n-k}=(1-\eta_n)\bar M_{n-1}+\eta_n\widehat M_n$. The first batch receives unit weight. Lag-corrected moment pooling (LAMP) solves for the pooled velocity $u_n$, averages it to obtain $\bar u_n$, and supplies the corrected velocity $d_n$ to the integrator,
\[
 (\bar S_n+\epsilon I)u_n=-\ii\bar F_n,\qquad
 \bar u_n=(1-\eta_n)\bar u_{n-1}+\eta_nu_n,\qquad d_n=2u_n-\bar u_n .
\]
Thus $\bar u_0=u_0$. Pooling the moments precedes inversion, and the velocity average uses the same normalized weights. At $\beta=1$, $d_n$ equals the ordinary single-batch velocity. Each evaluation draws $B$ fresh configurations.

Let $\Delta t$ be the duration of one full midpoint step and $dt=\Delta t/2$ the finite interval between its two velocity evaluations, as in the main text. In integrals we write the time differential as $\dd t$. For uniform steps, evaluation $n$ takes place at $t_n=n\,dt$ with parameters $\vartheta_n$. Full step $j$ starts from $\theta_j$ at $t_{2j}=j\,\Delta t$. The two stages share the same moment and velocity histories and give
\begin{equation}
 \begin{aligned}
 \vartheta_{2j}&=\theta_j,\qquad \vartheta_{2j+1}=\theta_j+dt\,d_{2j},\\
 \theta_{j+1}&=\theta_j+\Delta t\,d_{2j+1},\qquad
 t_{2j+1}=t_{2j}+dt .
 \end{aligned}\label{eq:midpoint}
\end{equation}
Here $d_{2j}$ and $d_{2j+1}$ are evaluated at their respective $(t_n,\vartheta_n)$ and are returned by the first and second calls to \textsc{Velocity} in Algorithm~1, respectively. In the stationary limit the weights are $a_k=\beta q^k$ for $k\ge0$. Their sum of squares $Q_\beta$ and the mean physical age $\tau$ are
\begin{equation}
 Q_\beta=\sum_{k\ge0}a_k^2=\frac{\beta}{2-\beta},\qquad
 \tau=\sum_{k\ge0}k\,dt\,a_k=dt\,\frac{1-\beta}{\beta}.\label{eq:tau}
\end{equation}
For nonuniform evaluation times, the actual mean age at evaluation $n$ is $\sum_{k=0}^n a_{n,k}(t_n-t_{n-k})$ for fixed $\beta$. This expression also applies across a refinement of the midpoint step.
% The theory note writes the finite evaluation interval dt as h. Continuous integration differentials use \dd t.

\section{Finite-batch velocity bias and mean-square error}\label{sec:fixed}

Fix $(t,\theta)$ and an entry $(i,j)$ of $S$. Write $D_{n,ij}=(\Sh_n-S)_{ij}$ for its single-batch error and $\bar D_{n,ij}=(\bar S_n-S)_{ij}$ for its pooled error. For independent batches from this state, $V_B=\E|D_{n,ij}|^2$ is the single-batch variance. At stationarity $\bar D_{n,ij}=q\bar D_{n-1,ij}+\beta D_{n,ij}$, and the fresh error is independent of the previous average. The stationary variance $V=\E|\bar D_{n,ij}|^2$ therefore satisfies $V=q^2V+\beta^2V_B$, giving $V=Q_\beta V_B$. The same weights multiply cross-covariances of tensor and force errors by $Q_\beta$. Equation~\eqref{eq:tau} then gives the variance-equivalent number of independent batches, $K_{\rm eff}=1/Q_\beta=1+2\tau/dt$.

\begin{theorem}[Fixed-state velocity bounds]\label{thm:fixed}
Let $a_k\ge0$ be deterministic weights summing to one, $Q_a=\sum_k a_k^2$, and $(\bar S,\bar F)=\sum_k a_k(\Sh_k,\Fh_k)$. Let $u=-\ii(\bar S+\epsilon I)^{-1}\bar F$ and let $v$ be the population velocity in Eq.~\eqref{eq:target}. Suppose the batches are independent, each tensor estimate is positive semidefinite, and the moment estimates are unbiased. For the errors of batch $k$, $D_k=\Sh_k-S$ and $\rho_k=-\ii(\Fh_k-F)-D_kv$, assume $\E\norm{D_k}_F^2\le\sigma_S^2/B$ and $\E\norm{\rho_k}^2\le\sigma_\rho^2/B$. Here $\sigma_S$ and $\sigma_\rho$ are nonnegative constants independent of $B$ and of the weights. Then
\begin{equation}
 \norm{\E u-v}\le\frac{\sigma_S\sigma_\rho}{\epsilon^2}\frac{Q_a}{B},\qquad
 \E\norm{u-v}^2\le\frac{\sigma_\rho^2}{\epsilon^2}\frac{Q_a}{B} .\label{eq:fixedbound}
\end{equation}
\end{theorem}

\begin{proof}
Write $\bar D=\sum_k a_k D_k=\bar S-S$ and $\bar\rho=\sum_k a_k\rho_k$. Independence and centering remove cross-batch terms in the second moments, giving $\E\norm{\bar D}_F^2\le Q_a\sigma_S^2/B$ and $\E\norm{\bar\rho}^2\le Q_a\sigma_\rho^2/B$. Subtracting the two velocity solves gives $u-v=(\bar S+\epsilon I)^{-1}\bar\rho$. Positivity bounds the inverse operator norm by $1/\epsilon$. For each realization of the pooled moments, this gives
\[
 \norm{u-v}\le \frac{\norm{\bar\rho}}{\epsilon}
 \le \frac{\norm{\bar F-F}+\norm{\bar S-S}_{\rm op}\,\norm{v}}{\epsilon}.
\]
For a single batch, $u=\hat v$, $\bar S=\Sh$ and $\bar F=\Fh$. Taking the expectation of the squared first inequality gives the mean-square bound in the theorem. For the mean bias use $(\bar S+\epsilon I)^{-1}=R_\epsilon-R_\epsilon\bar D(\bar S+\epsilon I)^{-1}$ and $\E\bar\rho=0$. Cauchy--Schwarz gives
\[
 \norm{\E(u-v)}=\norm{R_\epsilon\E[\bar D(\bar S+\epsilon I)^{-1}\bar\rho]}
 \le \epsilon^{-2}\big(\E\norm{\bar D}_F^2\,\E\norm{\bar\rho}^2\big)^{1/2} .
\]
Inserting the two moment bounds proves the first inequality.
\end{proof}

For stationary exponential weights $Q_a=\beta/(2-\beta)$. Thus one admissible constant in the Methods bias bound is $C=\sigma_S\sigma_\rho/\epsilon^2$. It can depend on the state, the parameter dimension and the chosen shift. The residual moment assumption follows from mean-square bounds on the individual tensor and force errors at fixed $v$. Taking $\beta\downarrow0$ at fixed $B$ drives the fixed-state mean-square error to zero. This comparison uses $B$ new configurations at each evaluation and the history of previously evaluated batches.

\subsection{Leading inverse bias and the corrected velocity}\label{app:proofs}
Expanding the inverse in Eq.~\eqref{eq:exactstd} gives $\E(\hat v-v)=-R_\epsilon\E[D R_\epsilon\rho]+R_\epsilon\E[D R_\epsilon D(S+\epsilon I+D)^{-1}\rho]$. For population-centered sample means, $D$ and $\rho$ are averages of $D_x$ and $\rho_x$, so $\E[D R_\epsilon\rho]=\langle D_x R_\epsilon\rho_x\rangle/B$. With empirical centering the leading term is the same. At fixed dimension, bounded single-configuration variables and fixed positive shift, the next cubic term has expectation $O(B^{-2})$. This follows by expanding in sample indices and using centering. The bounded inverse and fourth moments control the remaining fourth-order terms, giving Eq.~\eqref{eq:b0}.

Write $b^{[2]}_{\rm std}$ and $b^{[2]}_{\rm pool}$ for the terms quadratic in the moment errors in the single-batch and pooled mean velocity biases, respectively. For independent, identically distributed batches,
\begin{equation}
 \begin{aligned}
 b^{[2]}_{\rm pool}&=-R_\epsilon\sum_{k,l}a_k a_l\E[D_k R_\epsilon\rho_l]
 =Q_a\, b^{[2]}_{\rm std},\\
 b^{[2]}_{\rm std}&=-R_\epsilon\E[D R_\epsilon\rho] .
 \end{aligned}\label{eq:biasfactor}
\end{equation}
Only $k=l$ contributes. Equation~\eqref{eq:biasfactor} is an equality for the leading term, while Eq.~\eqref{eq:fixedbound} bounds the complete finite-batch bias. For example, $\beta=0.3$ gives $Q_\beta\simeq0.176$.

In a stationary fixed-state history, $\E\bar u_n=\E u_n$, so the lag-corrected output $d_n=2u_n-\bar u_n$ has the same mean as $u_n$. Its pointwise fluctuations depend on the additional velocity filter. Minkowski's inequality and Eq.~\eqref{eq:fixedbound} give the bound
\begin{equation}
 \E\norm{d_n-v}^2\le 9\,\sigma_\rho^2 Q_\beta/(B\epsilon^2) .\label{eq:correctedbound}
\end{equation}

\section{Lag along a prescribed trajectory}\label{sec:lag}

At fixed $B,\beta$, reducing the evaluation spacing $dt$ shortens the physical memory $\tau$ with the same fixed-state variance factor $Q_\beta$. A second comparison holds the physical mean age $\tau>0$ fixed and sets $\beta=dt/(dt+\tau)$. The sampling rate $B/dt$ then rises as $dt$ decreases and $Q_\beta=dt/(dt+2\tau)$. Both relations follow from Eq.~\eqref{eq:tau}.

To isolate deterministic lag, take exact moments along a prescribed smooth trajectory with a stationary prehistory. Let $\mu$ be the probability distribution of batch age $s\ge0$. For the discrete average it puts mass $a_k$ at $s=k\,dt$. Write $(\K g)(t)=\int_0^\infty g(t-s)\,\dd\mu(s)$ for the average of a scalar, vector or matrix function $g$, and $m_j=\int_0^\infty s^j\,\dd\mu(s)$ for the $j$th age moment. Dots denote time derivatives along the trajectory. Assume bounded derivatives through third order over the sampled history and a uniformly bounded regularized inverse. Taylor expansion gives $\K g=g-m_1\dot g+\tfrac12m_2\ddot g+O(m_3)$. Define $A_S=R_\epsilon\dot S$ and $G=-\ii F=(S+\epsilon I)v$. The velocity $u=(\K S+\epsilon I)^{-1}\K G$ obeys
\begin{equation}
 u=v-m_1\dot v+\tfrac12m_2\ddot v+(m_2-m_1^2)A_S\dot v+O(m_3) .\label{eq:ulagexp}
\end{equation}
A further average yields $\bar u=\K u$. In $d=2u-\bar u$, the contributions proportional to $m_1$ cancel and the residual is
\begin{equation}
 d-v=-m_1^2\ddot v+(m_2-m_1^2)A_S\dot v+O(m_3) .\label{eq:dlagexp}
\end{equation}
For stationary exponential weights, $m_1=\tau$ and $m_2-m_1^2=(dt)^2 q/\beta^2=\tau(\tau+dt)$. For fixed $0<\beta<1$ and $dt\to0$, both displayed second-order coefficients are $O(\tau^2)$. The constants in this description can depend on $\beta$. At $\beta=1$ the age distribution is concentrated at zero and the delay vanishes.

\subsection{Expansion and local sampling error}\label{app:lagproof}
Differentiating $G=(S+\epsilon I)v$ gives $\dot G=\dot S v+(S+\epsilon I)\dot v$ and $\ddot G=\ddot S v+2\dot S\dot v+(S+\epsilon I)\ddot v$. Insert the Taylor expansions of $\K S$ and $\K G$ in $(\K S+\epsilon I)u=\K G$. Matching terms through second order gives Eq.~\eqref{eq:ulagexp}. Substituting this expression into $d=2u-\K u$ gives Eq.~\eqref{eq:dlagexp}. If $S$ is constant then $u=\K v$ exactly and $d=2\K v-\K(\K v)$.

\begingroup
The diamond-lattice runs use $d_3=3u-3\K u+\K^2u$, where $\K^2u=\K(\K u)$. If $S$ is constant, $u=\K v$ and $d_3=[I-(I-\K)^3]v$, with $I$ here the identity on time-dependent velocities. The first two orders of the smoothing delay therefore cancel. For a varying tensor, Eq.~\eqref{eq:ulagexp} gives $u-\K v=(m_2-m_1^2)A_S\dot v+O(m_3)$. Applying $3I-3\K+\K^2$ to this second-order term preserves it to the order shown. For the stationary geometric weights,
\begin{equation}
 d_3-v=\tau(\tau+dt)(S+\epsilon I)^{-1}\dot S\,\dot v+O(m_3) .
 \label{eq:diamondlag}
\end{equation}
\endgroup

On this prescribed trajectory let $S_j,F_j$ be the population moments at evaluation $j$. The superscript $p$ denotes temporal averages of population moments, $S_n^p=\sum_{k\ge0}a_k S_{n-k}$ and $F_n^p=\sum_{k\ge0}a_k F_{n-k}$, with $u_n^p=-\ii(S_n^p+\epsilon I)^{-1}F_n^p$. Using the batch errors $D_j=\Sh_j-S_j$ and $\Delta F_j=\Fh_j-F_j$, the fluctuation about this exact pooled solve satisfies
\begin{equation}
 u_n-u_n^p=(\bar S_n+\epsilon I)^{-1}
 \sum_{k\ge0}a_k\big[-\ii\Delta F_{n-k}-D_{n-k}u_n^p\big] .\label{eq:movingidentity}
\end{equation}
Independent centered batches with uniform $O(1/B)$ second-moment bounds on the bracket give a root-mean-square error at most $C_{\rm samp}\sqrt{Q_\beta/B}$. For the corrected output $d_n=2u_n-\bar u_n$, the triangle inequality bounds the sampling error by three times this value. Hence, after startup and in the short-window regime described above,
\begin{equation}
 \norm{d_n-v(t_n)}_{L^2}\le C_{\rm lag}\tau^2+C_{\rm noise}\sqrt{Q_\beta/B},\qquad
 \norm{X}_{L^2}=(\E\norm{X}^2)^{1/2}.\label{eq:localbound}
\end{equation}
Here $v(t_n)$ is the population velocity on the prescribed path. The constants $C_{\rm samp}$ and $C_{\rm noise}$ depend on the shift and the uniform moment bounds. The lag constant $C_{\rm lag}$ also depends on the derivative bounds and can depend on the fixed pooling rate. A trajectory updated by sampled velocities requires control of feedback and of the finite startup history.

\section{Error over a finite evolution}\label{sec:final}

Fix a final time $T>0$. At batch size $B$, the single-batch solve defines a conditional mean velocity field $m_B(t,\theta)$. Let $\theta_B(t)$ be the deterministic trajectory generated by this field from the reference initial condition,
\begin{align}
 m_B(t,\theta)&=\E\big[-\ii(\Sh+\epsilon I)^{-1}\Fh\mid t,\theta\big],\label{eq:meanflow}\\
 \dot\theta_B&=m_B(t,\theta_B),\qquad \theta_B(0)=\theta_*(0).\label{eq:stdmean}
\end{align}
For trajectory derivatives, identify a complex parameter vector with the $2P$ real coordinates of its real and imaginary parts. Write $D_\theta$ for differentiation in these coordinates and $J_v(t)=D_\theta v(t,\theta_*(t))$ for the velocity Jacobian. The matrix $\Phi(t,s)$ propagates a linearized perturbation from time $s$ to $t$ and satisfies $\partial_t\Phi(t,s)=J_v(t)\Phi(t,s)$ with $\Phi(s,s)=I$. Under a uniform differentiable expansion of the mean field as in Eq.~\eqref{eq:b0}, variation of constants gives
\begin{equation}
 \theta_B(T)-\theta_*(T)=\frac{1}{B}\int_0^T\Phi(T,s)b_0(s,\theta_*(s))\,\dd s+O(B^{-2}).\label{eq:stdtraj}
\end{equation}
The time integral allows errors injected at different times to reinforce or cancel. Refining the time step at fixed $B$ leaves a systematic error whenever the modified flow has a different endpoint.

\begin{theorem}[Convergence with a fixed number of fresh samples per evaluation]\label{thm:global}
On $[0,T]$, assume that the population moments and regularized velocity are uniformly smooth on the region reached, Lipschitz in the parameters, and have bounded derivatives sufficient for second-order midpoint accuracy. Suppose batch errors satisfy Eq.~\eqref{eq:martingale} with conditional mean-square bounds of order $1/B$, each sampled tensor is positive semidefinite, and the sampled forces are uniformly bounded. For the two-stage update in Eq.~\eqref{eq:midpoint} with normalized startup weights,
\begin{equation}
 \left\|\max_{0\leq j\leq T/(\Delta t)}\norm{\theta_j-\theta_*(j\,\Delta t)}\right\|_{L^2}
 \le C_T\left((\Delta t)^2+\tau+\sqrt{\beta/B}+\sqrt{dt/B}\right).\label{eq:globalbound}
\end{equation}
The constant $C_T$ can depend on $T$, the shift and the stated uniform bounds, and is independent of $B$, $\beta$ and the step size. At fixed $B$, convergence follows on schedules with $dt\to0$, $\tau\to0$ and $dt/\tau\to0$. The physical window then shrinks while the number of evaluations it covers grows.
\end{theorem}

\subsection{Startup, adaptive stages and observables}\label{app:global}
In this proof $c$ denotes a finite constant that may change between estimates and depends only on the bounds in the theorem and on $T$. Bounded forces and the inverse bound $1/\epsilon$ bound $u_n$ and $d_n$, so consecutive stages are separated in time and parameter space by at most $c\,dt$. Population moments from $k$ stages earlier differ from the present ones by at most $c k\,dt$. For the normalized geometric weights, $dt\sum_{k=0}^n k a_{n,k}\le\tau$ and $\sum_{k=0}^n a_{n,k}^2\le\beta+1/(n+1)$. Conditional centering makes errors from distinct stages orthogonal in mean square. The pooled moment error relative to the current population moments is therefore bounded in $L^2$ by
\[
 c\left(\tau+\sqrt{\beta/B}+\frac{1}{\sqrt{B(n+1)}}\right).
\]
At evaluation $n$, write $v_n=v(t_n,\vartheta_n)$ for the exact-moment velocity at the sampled stage parameters from Eq.~\eqref{eq:midpoint}. Because $v_n$ is bounded, the regularized solve preserves the preceding error estimate. For any sequence $g_n$, write $\K_n g=\sum_{k=0}^n a_{n,k}g_{n-k}$. In $d_n-v_n=2(u_n-v_n)-\K_n(u-v)+(v_n-\K_n v)$ the last term is $O(\tau)$. Averaging the startup term also preserves its order. The weights decrease with $k$, so $\sum_{k=0}^n a_{n,k}(n-k+1)^{-1/2}\le (n+1)^{-1}\sum_{j=1}^{n+1}j^{-1/2}\le2/\sqrt{n+1}$.

Compared with a deterministic midpoint step started at the same $\theta_j$, the step error is bounded by $\Delta t\,\norm{d_{2j+1}-v_{2j+1}}+c\,\Delta t\,dt\,\norm{d_{2j}-v_{2j}}$. The local integration error is $O((\Delta t)^3)$. Summing the startup contribution costs $O(\sqrt{dt/B})$ on $[0,T]$. Applying the discrete Gronwall inequality to the accumulated errors proves Eq.~\eqref{eq:globalbound}. This estimate includes the transient and parameter feedback, which explains the $O(\tau)$ term in the trajectory bound.

For the single-batch comparison, let $\theta_j^{\rm std}$ be the parameter vector returned by the single-batch midpoint method after $j$ full steps. Suppose the conditional mean velocity at each stage is $m_B$, that this field is Lipschitz, and that the centered velocity has conditional variance $O(1/B)$. The accumulated centered midpoint noise is $O(\sqrt{\Delta t/B})$ in $L^2$ by conditional orthogonality. The perturbation of the midpoint stage and the mean-flow integration error contribute at most $O(\Delta t)$ under these bounds. Thus $\norm{\theta_j^{\rm std}-\theta_B(j\,\Delta t)}_{L^2}=O(\Delta t+\sqrt{\Delta t/B})$. If $\theta_B(T)\ne\theta_*(T)$, the converging LAMP schedule eventually has smaller root-mean-square endpoint error than the single-batch method at the same $B$ and stage spacing. Both use $2B$ fresh configurations per full step, so the fresh sample count over $[0,T]$ increases as $\Delta t$ decreases.

For a differentiable, real-valued final observable $\mathcal A(T,\theta)$, let $\delta\mathcal A(T)$ denote the change from its reference value $\mathcal A(T,\theta_*(T))$ induced by an additive velocity bias $b(t)$. To first order,
\begin{equation}
 \delta\mathcal A(T)=\int_0^T D_\theta\mathcal A(T,\theta_*(T))\,\Phi(T,s)b(s)\,\dd s
 +\text{higher-order terms}.\label{eq:obs}
\end{equation}
If the propagated quadratic inverse bias dominates and pooling multiplies its time profile by $Q_\beta$, its contribution to the observable is reduced by that factor. Let $B_{\rm std}$ and $B_{\rm LAMP}$ be the fresh configurations per evaluation for the two methods. In this regime, matching their leading systematic errors gives $B_{\rm std}/B_{\rm LAMP}\simeq 1/Q_\beta$ at the same evaluation schedule. The total observable error also depends on lag, run-to-run variance and nonlinear propagation.

\section{An exactly solvable spin model}\label{sec:example}

Consider $N$ spins with configurations $x=(x_1,\ldots,x_N)$, $x_i=\pm1$. Let $\sigma_i^x$ and $\sigma_i^z$ denote Pauli operators on site $i$. For real local fields $h_i$ and purely imaginary values of the parameters $\theta_i$, take
\begin{equation}
 \psi_\theta(x)=2^{-N/2}\exp\!\left(\tfrac12\sum_{i=1}^N\theta_i x_i\right),\qquad H=\sum_{i=1}^N h_i\sigma_i^z .\label{eq:product}
\end{equation}
The Born distribution is uniform and $O_i=x_i/2$. Each eigenvalue of the population QGT is $s_0=1/4$. Write $v^{(0)}$ for the velocity at zero shift and $\gamma_\epsilon$ for the factor by which the chosen shift scales it. In the force convention of Eq.~\eqref{eq:target},
\begin{equation}
 \begin{gathered}
 S=s_0 I,\qquad F_i=h_i/2,\qquad v_i^{(0)}=-2\ii h_i,\\
 -\ii F=S v^{(0)},\qquad v=\gamma_\epsilon v^{(0)},\qquad \gamma_\epsilon=\frac{s_0}{s_0+\epsilon}.
 \end{gathered}\label{eq:productmom}
\end{equation}
The population metric has condition number one. The centered local energy is a linear combination of the centered scores, so every batch obeys $-\ii\Fh=\Sh v^{(0)}$. For a positive semidefinite matrix $A$ put $f_\epsilon(A)=A(A+\epsilon I)^{-1}$. Then $\hat v=f_\epsilon(\Sh)v^{(0)}$. Let $\bar S_\beta$ and $u_\beta=f_\epsilon(\bar S_\beta)v^{(0)}$ denote the pooled matrix and velocity at stationarity for rate $\beta$. Signed permutations of spin coordinates preserve the law of $\bar S_\beta$. Thus $\E f_\epsilon(\bar S_\beta)=\gamma_{N,B,\beta}I$, which defines the mean attenuation factor at the fixed shift $\epsilon$. The mean velocity is $\E u_\beta=\gamma_{N,B,\beta}v^{(0)}$.

Because $f_\epsilon(A)=I-\epsilon(A+\epsilon I)^{-1}$ is operator concave, averaging matrices before applying $f_\epsilon$ gives
\begin{equation}
 0\le \gamma_{N,B,1}\le \gamma_{N,B,\beta}\le\gamma_\epsilon,\qquad
 \gamma_{N,B,\beta}\to\gamma_\epsilon\quad(\beta\downarrow0).\label{eq:monotone}
\end{equation}
For identically distributed independent batches, the expected attenuation is symmetric and concave in their weights. The largest $m$ geometric weights sum to $1-(1-\beta)^m$ and increase with $\beta$. Majorization therefore orders the attenuation monotonically. The limit follows from $\bar S_\beta\to S$ in mean square at fixed $N,B$.

\subsection{Finite-batch bounds and ordered limits}\label{app:example}
Define $V_{N,B}=(N-1)/(B-1)+2/[B(B-1)]$. A diagonal entry of $\Sh$ has variance $2s_0^2/[B(B-1)]$ by the fourth moment of a Rademacher spin. An off-diagonal entry has variance $s_0^2/(B-1)$ by independence of the two spins. Signed-permutation symmetry and summation over one row give
\begin{equation}
 \E[(\Sh-S)^2]=s_0^2 V_{N,B} I,\qquad
 \E[(\bar S_\beta-S)^2]=Q_\beta s_0^2 V_{N,B} I .\label{eq:exactD2}
\end{equation}
Write $\bar D=\bar S_\beta-s_0 I$ for the pooled tensor error and $s_\epsilon=s_0+\epsilon$ for the shifted population eigenvalue. For Hermitian matrices, $M_1\preceq M_2$ means that $M_2-M_1$ is positive semidefinite. The resolvent identity and $\E\bar D=0$ give
\begin{equation}
 \gamma_\epsilon I-\E f_\epsilon(\bar S_\beta)
 =\frac{\epsilon}{s_\epsilon^2}\E[\bar D(\bar S_\beta+\epsilon I)^{-1}\bar D]
 \preceq\frac{\E[\bar D^2]}{s_\epsilon^2}.\label{eq:beta-resolvent-bound}
\end{equation}
In particular, for every $N\ge1$, $B\ge2$ and $0<\beta\le1$,
\begin{equation}
 0\le\gamma_\epsilon-\gamma_{N,B,\beta}\le\frac{s_0^2}{s_\epsilon^2}Q_\beta V_{N,B}.\label{eq:beta-size-all}
\end{equation}
At fixed $B$ and for $v^{(0)}\ne0$, let $\beta_N$ denote a pooling rate chosen for system size $N$. A schedule with $\beta_N N/(B-1)\to0$ yields
\begin{equation}
 \frac{\norm{\E u_{\beta_N}-v}}{\norm{v}}\longrightarrow0 .\label{eq:beta-size-separation}
\end{equation}
A single empirically centered batch has rank at most $B-1$, so $\Tr f_\epsilon(\Sh)\le B-1$. Consequently
\begin{equation}
 \gamma_{N,B,1}\le\frac{B-1}{N},\qquad
 \frac{\norm{\E\hat v-v}}{\norm{v}}
 \ge\max\!\left(0,1-\frac{B-1}{\gamma_\epsilon N}\right).\label{eq:size}
\end{equation}
Holding $\beta>0$ fixed also has a large-$N$ limit. For any integer $K\ge 1$, the matrix formed from the $K$ newest batches has rank at most $K(B-1)$. The remaining positive tail has expected trace $Ns_0(1-\beta)^K$. Adding the rank-limited part increases $f_\epsilon$ by a positive matrix bounded by $I$ of rank at most $K(B-1)$, as follows from the resolvent identity. Since $\Tr f_\epsilon(A)\le \Tr A/\epsilon$ for positive $A$,
\begin{equation}
 \gamma_{N,B,\beta}\le\frac{K(B-1)}{N}+\frac{s_0}{\epsilon}(1-\beta)^K .\label{eq:fixedBetaSizeBound}
\end{equation}
Choosing $K=\lceil\sqrt N\rceil$ shows that $\gamma_{N,B,\beta}\to0$ for fixed $B,\beta$ as $N\to\infty$.

At fixed $N$ and large $B$, expanding $f_\epsilon(s_0 I+D)$ through quadratic order and using Eq.~\eqref{eq:exactD2} gives the following expressions, with $C_v=\epsilon s_0^2/s_\epsilon^3$. Subscripts on $O(\cdot)$ indicate additional parameters on which the remainder constant may depend.
\begin{align}
 \gamma_\epsilon-\gamma_{N,B,1}&=C_v(N-1)/B+O_N(B^{-2}),\label{eq:pertN}\\
 \gamma_\epsilon-\gamma_{N,B,\beta}&=Q_\beta C_v(N-1)/B+O_{N,\beta}(B^{-2}).\label{eq:pertNpool}
\end{align}
In this family the $N-1$ off-diagonal fluctuations per row produce the size dependence, even though the population QGT is diagonal.

To obtain a final observable, set $h_i=h_0>0$ and $\theta_i(0)=\ii\pi/2$ for every site, and write $\chi=2h_0T$. The transverse magnetization per spin is $m_x=N^{-1}\sum_i\langle\sigma_i^x\rangle_\psi$, where $\langle\mathcal O\rangle_\psi=\langle\psi_\theta|\mathcal O|\psi_\theta\rangle/\langle\psi_\theta|\psi_\theta\rangle$ denotes a quantum expectation. Writing $\theta_i=\ii\phi_i$ gives $\langle\sigma_i^x\rangle_\psi=\cos\phi_i$. The regularized population value at $T$ is $\sin(\chi\gamma_\epsilon)$. At fixed $N,B,\beta$, the sampled magnetization tends to $\sin(\chi\gamma_{N,B,\beta})$ as $\Delta t\to0$. Indeed, the batch law along this imaginary-parameter trajectory is state independent. The contribution of batches $k$ evaluations back decays geometrically in the filtered moments. The regularized solve is Lipschitz on these bounded moments, and the second average also has summable memory. The mean-square limit of the time average of midpoint velocities is therefore $\E d_n=\E u_\beta$, with a startup interval of vanishing physical duration.

Define $\mathcal E_x^{\rm LAMP}=|\sin(\chi\gamma_{N,B,\beta})-\sin(\chi\gamma_\epsilon)|$ as the absolute magnetization error in this small-step limit, and $\mathcal E_x^{\rm std}$ as its value at $\beta=1$. For $0<\chi\gamma_\epsilon<\pi/2$, monotonicity of the sine gives $\mathcal E_x^{\rm LAMP}\le\mathcal E_x^{\rm std}$. The inequality is strict for $\beta<1$ when sampling fluctuates in an active field direction. The sine is $1$-Lipschitz, hence
\begin{equation}
 0\le\mathcal E_x^{\rm LAMP}\le \chi\,s_0^2Q_\beta V_{N,B}/s_\epsilon^2 .\label{eq:beta-final-all}
\end{equation}
With $C_x=\chi\cos(\chi\gamma_\epsilon)C_v$, the fixed-$N$ expansions are
\begin{align}
 \mathcal E_x^{\rm std}&=C_x(N-1)/B+O_N(B^{-2}),\label{eq:finalsizeSTD}\\
 \mathcal E_x^{\rm LAMP}&=Q_\beta C_x(N-1)/B+O_{N,\beta}(B^{-2}).\label{eq:finalsizeLAMP}
\end{align}
Taking the small-step limit first, Eq.~\eqref{eq:size} gives $\mathcal E_x^{\rm std}\to\sin(\chi\gamma_\epsilon)$ as $N\to\infty$ at fixed $B$. The decreasing-$\beta_N$ schedule in Eq.~\eqref{eq:beta-size-separation} instead gives a vanishing LAMP deviation in this model.

\section{Weak tensor directions in a restricted Boltzmann machine}\label{sec:rbm}

Consider a restricted Boltzmann machine with $N$ visible spins $x_i=\pm1$ and $M=\alpha N$ hidden units, where $\alpha$ is the hidden-unit density. The complex variational parameters are the visible biases $a_i$, hidden biases $b_\mu$, weights $W_{\mu i}$ and pair Jastrow coefficients $v_{ij}$. With $A_\mu(x)=b_\mu+\sum_i W_{\mu i}x_i$, the unnormalized wavefunction is
\begin{equation}
 \psi_\theta(x)=\exp\!\left(\sum_i a_i x_i+\sum_{i<j}v_{ij}x_i x_j\right)
 \prod_{\mu=1}^M \cosh A_\mu(x).\label{eq:rbmansatz}
\end{equation}
The logarithmic derivatives sampled in the QGT and force are
\begin{equation}
 O_{a_i}=x_i,\quad O_{b_\mu}=\tanh A_\mu,\quad
 O_{W_{\mu i}}=x_i\tanh A_\mu,\quad O_{v_{ij}}=x_i x_j .\label{eq:rbmfeatures}
\end{equation}
Shared parameters give sums of these derivatives by the chain rule. In the annealing Hamiltonian $H(t)=2\pi[-\Gamma(s)\sum_i\sigma_i^x+J(s)\sum_{i<j}J_{ij}\sigma_i^z\sigma_j^z]$, $s=t/t_a$ is time in units of the anneal duration $t_a$, $\Gamma(s)$ and $J(s)$ are the transverse-field and interaction schedules, and $J_{ij}$ are the physical Ising couplings. The local energy on a configuration of nonzero amplitude is
\[
 E_{\rm loc}(x,t)=2\pi\left[J(s)\sum_{i<j}J_{ij}x_i x_j-\Gamma(s)\sum_i\frac{\psi_\theta(x^{(i)})}{\psi_\theta(x)}\right].
\]
Here $x^{(i)}$ is $x$ with spin $i$ flipped. Extending the pair coefficients by $v_{ji}=v_{ij}$ for $i<j$, the ratio is
\[
 \frac{\psi_\theta(x^{(i)})}{\psi_\theta(x)}=
 \exp\!\left(-2a_ix_i-2x_i\sum_{j\ne i}v_{ij}x_j\right)
 \prod_\mu\frac{\cosh(A_\mu(x)-2W_{\mu i}x_i)}{\cosh A_\mu(x)} .
\]
These expressions determine the joint tensor and force fluctuations. For example, suppose $\tanh A_\mu(x)$ is close to a complex constant $c_\mu$ on typical configurations. The feature $O_{W_{\mu i}}-c_\mu O_{a_i}=x_i(\tanh A_\mu-c_\mu)$ can then have small variance. If both parameters vary independently, the normalized QGT Rayleigh quotient in this direction is $\Var(O_{W_{\mu i}}-c_\mu O_{a_i})/(1+|c_\mu|^2)$, where $\Var(f)=\langle|f-\langle f\rangle|^2\rangle$.

\subsection{Spectral accuracy at a fixed state}\label{app:rbm}
Let $\lambda_j(S)$ and $\lambda_j(\bar S_\beta)$ denote eigenvalues in descending order of the population QGT and the stationary pooled estimator. With $\sigma_S$ as in Theorem~\ref{thm:fixed}, independent unbiased batches give $\E\norm{\bar S_\beta-S}_F^2=Q_\beta\E\norm{\Sh-S}_F^2$. The Hermitian eigenvalue perturbation inequality bounds the maximum eigenvalue error by $\norm{\bar S_\beta-S}_{\rm op}\le\norm{\bar S_\beta-S}_F$. For any absolute tolerance $\delta>0$, Markov's inequality for the squared Frobenius norm bounds the probability over batches,
\begin{equation}
 \Pr\!\left(\max_j|\lambda_j(\bar S_\beta)-\lambda_j(S)|>\delta\right)
 \le \frac{Q_\beta\sigma_S^2}{B\delta^2}.\label{eq:rbmspectral}
\end{equation}
This bounds the probability of exceeding a fixed absolute spectral tolerance. Figure~1b in the main text illustrates the resulting improvement schematically. Its label $\tau/dt$ gives the mean batch age in evaluation intervals. At fixed absolute tolerance, pooling divides the upper bound in Eq.~\eqref{eq:rbmspectral} by $K_{\rm eff}$. At fixed failure probability, the sufficient absolute tolerance from this bound falls by $\sqrt{K_{\rm eff}}$. The noise-floor arrow is schematic. Whether a particular weak direction can contribute reliably to the velocity also depends on its force fluctuations, its evolution over the window and the diagonal shift. For example, the product $\tau\norm{(S+\epsilon I)^{-1}\dot S}_{\rm op}$ measures the change of the metric relative to the regularized inverse over one mean age.

\section{Velocity noise, stability and choice of pooling rate}\label{sec:scope}

\subsection{Pointwise noise and accumulated midpoint noise}\label{app:noise}
Consider a stationary linearization at fixed time and state with independent batches. The centered single-batch velocity noise to first order is $\xi_n=R_\epsilon\rho_n$, where $\rho_n$ is the batch residual of Theorem~\ref{thm:fixed}. Its leading variance coefficient $V_v$ is determined by the one-configuration residual $\rho_x$ of Sec.~\ref{sec:problem},
\begin{equation}
 \E\norm{\xi_n}^2=V_v/B+O(B^{-2}),\qquad V_v=\langle\norm{R_\epsilon\rho_x}^2\rangle .\label{eq:optnnoise}
\end{equation}
The linearized uncorrected velocity applies weights $a_k=\beta q^k$ to $\xi_{n-k}$. A second average applies the same weights again. The star between the two sequences denotes discrete convolution, $(a*a)_k=\sum_{\ell=0}^k a_\ell a_{k-\ell}$. The resulting weights of the corrected velocity are
\begin{equation}
 c_k=2a_k-(a*a)_k=\beta q^k[2-\beta(k+1)],\qquad k\ge0 .\label{eq:optck}
\end{equation}
For the geometric weights this convolution equals $\beta^2(k+1)q^k$. The sum of the squared corrected weights and its small-$\beta$ expansion are
\begin{equation}
 Q_d(\beta)=\sum_{k\ge0}c_k^2=\frac{\beta(5\beta^2-14\beta+10)}{(2-\beta)^3},\qquad
 Q_d(\beta)=\tfrac54\beta+O(\beta^2) .\label{eq:optQd}
\end{equation}
Thus the leading pointwise variance of $d_n$ is $V_v Q_d(\beta)/B$, while the quadratic inverse bias still carries $Q_\beta$. At $\beta=1$ both factors equal one.

For temporal accumulation, let $\varphi$ be angular frequency in radians per evaluation. The discrete frequency response of moment averaging is $H_0(\varphi)=\sum_{k\ge0}a_k e^{-\ii k\varphi}=\beta/(1-q e^{-\ii\varphi})$. The corrected response is $H_c(\varphi)=2H_0(\varphi)-H_0(\varphi)^2$. Its zero-frequency gain $H_c(0)=1$ fixes the sum of all autocovariances of filtered white noise. For frozen additive noise the midpoint step accumulates only the odd-indexed velocity evaluations to leading order. Sampling every second output combines the responses at zero frequency and at the Nyquist frequency $\varphi=\pi$. Relative to unfiltered odd evaluations, the long-run variance factor is
\begin{equation}
 A_\beta=\frac{|H_c(0)|^2+|H_c(\pi)|^2}{2}
 =\tfrac12\left[1+\left(\frac{\beta(4-3\beta)}{(2-\beta)^2}\right)^2\right].\label{eq:midnoise}
\end{equation}
This calculation uses a stationary history and an integration time long compared with the averaging window.

For a continuous-time stability calculation, let $\omega$ be the angular frequency of the unfiltered mode $e^{\ii\omega t}$ and $\lambda$ the exponent of the filtered mode $e^{\lambda t}$. Continuous exponential averaging and its lag correction have transfer functions $\widetilde H_0(\lambda)=(1+\lambda\tau)^{-1}$ and $\widetilde H_c(\lambda)=(1+2\lambda\tau)/(1+\lambda\tau)^2$, respectively. Let $\lambda_{\rm EMA}$ and $\lambda_{\rm LAMP}$ be the roots near $\ii\omega$ of $\lambda=\ii\omega\widetilde H_0(\lambda)$ and $\lambda=\ii\omega\widetilde H_c(\lambda)$. Their real parts give the growth rates, $\operatorname{Re}\lambda_{\rm EMA}=\omega^2\tau+O(\tau^2)$ and $\operatorname{Re}\lambda_{\rm LAMP}=2\omega^4\tau^3+O(\tau^4)$. For a discrete nonlinear trajectory, stability also depends on the propagation of perturbations through the two midpoint stages and the stored averages.

\begingroup
\noindent\textit{Midpoint amplification for the diamond-lattice filter.}
Consider the constant-tensor test equation $\dot y=\ii\omega y$ and write $x=\omega\Delta t$. For standard midpoint, the magnitude of the one-step multiplier is $|1+\ii x-x^2/2|=\sqrt{1+x^4/4}$. For $d_3$, carry three normalized stationary exponential averages across both evaluations of the step. At stage $n$ with input $Y_n$, let $w_{n,0}=\ii xY_n$ and set
\begin{equation}
 \begin{aligned}
  w_{n,l}&=(1-\beta)w_{n-1,l}+\beta w_{n,l-1},\qquad l=1,2,3,\\
  g_n&=3w_{n,1}-3w_{n,2}+w_{n,3}.
 \end{aligned}\label{eq:diamondgain}
\end{equation}
Here $g_n$ is the corrected velocity multiplied by $\Delta t$. A full step uses $Y_{2j}=y_j$, $Y_{2j+1}=y_j+g_{2j}/2$ and $y_{j+1}=y_j+g_{2j+1}$. Its amplification is the spectral radius (largest eigenvalue magnitude) of this linear update on $y_j$ and the three stored averages. At $\beta=0.5$ and $x\simeq0.61$, the gain is $1.012$, compared with $1.017$ for standard midpoint. These are the rounded factors used in Methods for the scalar test at four times the transverse-field angular frequency. Both permit growth. The comparison measures the change in per-step amplification at this frequency.
\endgroup

\subsection{Approximate local choices of the pooling rate}\label{app:optbeta}
Work after startup on a smooth, nearly frozen reference trajectory with equally spaced evaluations. Section~\ref{sec:lag} gives the leading deterministic error vector
\begin{equation}
 L_\beta(t)=\frac{(dt)^2}{\beta^2}\left[qA_S(t)\dot v(t)-q^2\ddot v(t)\right],\qquad A_S=R_\epsilon\dot S .\label{eq:optlag}
\end{equation}
This expression gives $L_1=0$. To combine the short-window expansion with Eq.~\eqref{eq:optQd}, assume that the inverse and the noise covariance vary little over the history. A leading model for the pointwise mean-square error (MSE) of the velocity is
\begin{equation}
 \mathcal J_v(\beta;t)=\frac{V_v(t)}{B}Q_d(\beta)+
 \frac{(dt)^4 q^2}{\beta^4}\norm{A_S(t)\dot v(t)-q\ddot v(t)}^2 .\label{eq:optfull}
\end{equation}
The model retains the linearized noise variance and squared deterministic lag. Higher-order terms include the squared inverse bias, its cross term with lag and changes in the noise covariance. The noise term rises with $\beta$ since $Q_d'(\beta)=4(1-\beta)(5-4\beta)/(2-\beta)^4>0$ for $0<\beta<1$.

For $\beta\ll1$ with $dt/\beta$ still short on physical evolution scales, define the local lag coefficient $\ell=A_S\dot v-\ddot v$. If $V_v>0$ and $\ell\ne0$, the leading objective and its interior minimizer are
\begin{equation}
 \mathcal J_v\simeq \frac{5V_v}{4B}\beta+\frac{(dt)^4\norm{\ell}^2}{\beta^4},\qquad
 \beta_{\rm MSE}\simeq\left(\frac{16B(dt)^4\norm{\ell}^2}{5V_v}\right)^{1/5}.\label{eq:optonefifth}
\end{equation}
For systematic velocity bias, write $b_0(t)=b_0(t,\theta_*(t))$ for the coefficient of Eq.~\eqref{eq:b0} along the reference trajectory. The triangle inequality gives the local budget for the two retained mean-error vectors,
\begin{equation}
 \mathcal J_{\rm bias}(\beta;t)=\frac{Q_\beta}{B}\norm{b_0(t)}+\norm{L_\beta(t)} .\label{eq:optbias}
\end{equation}
Vector cancellation can make the actual leading error smaller. In the same small-$\beta$ regime, with $b_0\ne0$ and $\ell\ne0$,
\begin{equation}
 \mathcal J_{\rm bias}\simeq\frac{\norm{b_0}}{2B}\beta+\frac{(dt)^2\norm{\ell}}{\beta^2},\qquad
 \beta_{\rm bias}\simeq\left(\frac{4B(dt)^2\norm{\ell}}{\norm{b_0}}\right)^{1/3}.\label{eq:optthird}
\end{equation}
Both optima are conditional on the local expansions and the stated nondegeneracy assumptions. A vanishing $\ell$ requires retaining higher age moments. At fixed $dt$, taking $\beta\to0$ makes $\tau$ diverge and leaves the short-window regime. At moderate $\beta$, Eq.~\eqref{eq:optfull} can be minimized over the range consistent with slow moment variation and acceptable finite-time amplification of the linearized update. A changing $\beta$ also changes the weights and their age moments.

\subsection{Choosing the rate for a final observable}
Let $\mathcal A(T,\theta)$ be a differentiable real-valued observable. An error in velocity at time $t$ affects its final value through the sensitivity vector $\lambda_{\mathcal A}(t)$. With the real coordinates and Jacobian $J_v$ of Sec.~\ref{sec:final}, this vector satisfies the following terminal-value problem, where $\top$ denotes ordinary transpose and $\nabla_\theta\mathcal A$ is the column gradient in those coordinates,
\begin{equation}
 -\dot\lambda_{\mathcal A}=J_v(t)^\top\lambda_{\mathcal A},\qquad
 \lambda_{\mathcal A}(T)=\nabla_\theta\mathcal A(T,\theta_*(T)).\label{eq:optadjoint}
\end{equation}
In the slow-variation regime, the leading systematic terms from the frozen inverse solve and from lag give the linearized estimate
\begin{equation}
 \delta\mathcal A_{\rm sys}(\beta)\simeq\int_0^T\lambda_{\mathcal A}(t)^\top
 \left[\frac{Q_\beta}{B}b_0(t)+L_\beta(t)\right]\dd t .\label{eq:optAmean}
\end{equation}
All coefficients are evaluated on the reference trajectory. In real parameter coordinates, let $\zeta_\beta(t_n)=d_n-\E d_n$ be the centered corrected velocity noise at evaluation $n$. Write $C_\beta(t,s)=\E[\zeta_\beta(t)\zeta_\beta(s)^\top]$ for its two-time covariance. To the same linear order, the variance propagated to the observable is
\begin{equation}
 \mathcal V_{\mathcal A}(\beta)\simeq\int_0^T\!\int_0^T
 \lambda_{\mathcal A}(t)^\top C_\beta(t,s)\lambda_{\mathcal A}(s)\,\dd t\,\dd s.\label{eq:optAvar}
\end{equation}
For discrete midpoint data the integrals represent sums with the corresponding stage weights. The approximate final mean-square error is $|\delta\mathcal A_{\rm sys}|^2+\mathcal V_{\mathcal A}$. It depends on the correlations across times and on their projection onto the observable. Discretization and nonlinear feedback can contribute additional corrections at finite step size or noise amplitude.

The coefficients in these local estimates can be evaluated from the population reference problem. Differentiating $(S+\epsilon I)v=-\ii F$ along the reference path at fixed shift gives
\begin{equation}
 \dot v=R_\epsilon(-\ii\dot F-\dot S\,v),\qquad
 \ddot v=R_\epsilon(-\ii\ddot F-\ddot S\,v-2\dot S\,\dot v).\label{eq:optderivatives}
\end{equation}
The local estimates use the instantaneous inverse $R_\epsilon$ and the local sampling law. In an evolving system one must also assess the finite-time amplification of perturbations by the discrete midpoint update, including its memory variables. This can restrict the admissible rates even where the local expansion is accurate.

\subsection{Effective regularization in a Gaussian design model}\label{app:kappa}
An effective scalar shift provides another description in a proportional Gaussian random-design model, in which the number of features and observations grow at fixed ratio. Assume independent Gaussian observations with feature covariance $S$ and a linear-regression residual of conditional mean zero given the features. Let $s_1,\ldots,s_P$ be the eigenvalues of $S$ and $\nu=B-1$ the number of centered degrees of freedom. The effective dimension $d_{\rm eff}(\epsilon')$ at a trial shift $\epsilon'>0$ and the model's effective shift $\epsilon_{\rm eff}$ satisfy
\begin{equation}
 d_{\rm eff}(\epsilon')=\Tr[S(S+\epsilon'I)^{-1}]=\sum_{j=1}^P\frac{s_j}{s_j+\epsilon'},\qquad
 \frac{\epsilon}{\epsilon_{\rm eff}}+\frac{d_{\rm eff}(\epsilon_{\rm eff})}{\nu}=1 .
\end{equation}
For $\epsilon>0$ the left side of the second equation decreases continuously from infinity to zero as $\epsilon_{\rm eff}$ increases from zero to infinity. There is a unique solution, with $\epsilon_{\rm eff}\ge\epsilon$. For general variational wavefunctions, the joint distribution of the sampled metric and force also enters the mean velocity through the residual $\rho$ in Eq.~\eqref{eq:exactstd}. This dependence is one reason to express the finite-batch bound directly in terms of the joint moment errors.

\section{Sample requirement and cost}\label{sec:cost}

\subsection{Batch size relative to the number of parameters}
Each of the $B$ sampled configurations gives a vector of $P$ logarithmic derivatives, one per variational parameter. Subtracting the batch mean makes the vectors sum to zero, so the estimated quantum geometric tensor $\Sh$ has rank at most $\min(P,B-1)$. Assume the configurations are independent draws. The components within each draw may be correlated. If every centered projection of the logarithmic-derivative vector has sub-Gaussian tails on the scale of its standard deviation, with a common bound across directions, covariance estimation gives $\E\norm{\Sh-S}_{\rm op}\le C(\sqrt{P/B}+P/B)\norm{S}_{\rm op}$, where $S$ is the population tensor and $C$ depends on the tail bound~\cite{vershynin2018high}. For a given batch, $\norm{\Sh-S}_{\rm op}$ is the largest absolute error in the variance along any unit direction in parameter space.

Consider an isotropic model with $S=I$ and independent standardized components. Write $\nu=B-1$. As $P$ and $\nu$ grow with $P/\nu\to c\in(0,1)$, the limiting distribution of sample eigenvalues has edges $(1\pm\sqrt{c})^2$~\cite{marchenko1967distribution}. Every population eigenvalue is one. The lower sample edge $(1-\sqrt{c})^2$ approaches zero as $c$ approaches one from below. For independent real Gaussian observations with positive definite covariance $S$, the effect on the mean inverse can be calculated exactly. With $\Sh$ normalized by $\nu$ and $\nu>P+1$, $\E[\Sh^{-1}]=[\nu/(\nu-P-1)]S^{-1}$~\cite{muirhead1982aspects}. The factor exceeds one because inversion gives disproportionately large weight to small sampled eigenvalues. In LAMP, the diagonal shift $\epsilon>0$ gives a sampled eigenvalue $\lambda$ weight $1/(\lambda+\epsilon)$, so $\norm{(\Sh+\epsilon I)^{-1}}_{\rm op}\le 1/\epsilon$. The solvable model in Eqs.~\eqref{eq:size} and~\eqref{eq:pertN} gives a separate example of rank loss and size-dependent bias.

For independent, identically distributed batches drawn at the same state and time, stationary pooling divides the joint covariance of the tensor and force estimates by the effective number of batches $K_{\rm eff}=(2-\beta)/\beta$, where $\beta$ is the weight of the newest batch. The leading bias from inversion is reduced by the same factor (Sec.~\ref{sec:fixed}). This motivates modeling the relative spin-correlation error $\epsilon_c$ at the end of the anneal as
\begin{equation}
 \epsilon_c\simeq A\left(\frac{P}{K_{\rm eff}B}\right)^{\gamma},\label{supp:eq:eB}
\end{equation}
where $A$ and $\gamma$ are fit parameters. We test the size dependence in 7-ns biclique anneals, holding $B=2^{15}$ and $\beta=0.3$ fixed ($K_{\rm eff}=17/3$). At $N=24$, 36 and 48 spins, the correlation errors are $1.79\%$, $2.92\%$ and $3.63\%$, respectively (Fig.~3c of the main text). With $P=2.5N(N+1)$, the corresponding $B/P$ values are 21.8, 9.8 and 5.6. Fitting Eq.~\eqref{supp:eq:eB} by least squares in logarithms gives $\gamma=0.524$ and $A=0.228$, with a root-mean-square residual of $0.036$ in $\ln\epsilon_c$. Expressed in terms of $P/B$, the same fit has prefactor $A/K_{\rm eff}^{\gamma}\simeq0.0919$.

\subsection{Cost of an anneal}
Per evaluation, sampling and local energies of the densely connected Hamiltonian cost $\propto BN^2$, dense accumulation of $S$ costs $\propto BP^2$ and the dense solve costs $\propto P^3$. Pooling adds $O(P^2)$. Under Eq.~\eqref{supp:eq:eB} the batch for a specified target error is $B=(A/\epsilon_c)^{1/\gamma}P/K_{\rm eff}$. With $c_1,c_2,c_3$ the sampling, accumulation and solve cost coefficients, the leading cost of an anneal with $n_t$ evaluations is
\begin{equation}
 C\simeq n_t\Big[\big(c_1N^2+c_2P^2\big)\frac{P}{K_{\rm eff}}\Big(\frac{A}{\epsilon_c}\Big)^{1/\gamma}+c_3P^3\Big],\label{supp:eq:cost}
\end{equation}
as in the cost expression in Methods. For $P\propto N^2$ at fixed $n_t$, target error and pooling rate, sampling contributes $N^4$, while dense tensor accumulation and solution contribute $N^6$. The GH200 hours of Fig.~3g, rescaled to $B=2^{17}(N/120)^2$, are 0.038, 0.21, 0.71, 2.2, 5.9, 11, 72 and 131 at $N=24$, 36, 48, 60, 72, 84, 108 and 120. A power law fitted over these sizes gives $N^{5.06}$. A fit to $aN^4+bN^6$ gives local exponents of 4.3 at $N=24$, 5.1 at $N=60$ and 5.6 at $N=120$.

Two scenarios illustrate the uncertainty of extrapolating to $N=1000$. The batch rule gives $P\approx2.5\times10^6$ and $B\approx 2^{23}$. Dense accumulation and solution then take approximately $5\times10^{19}$ and $1.6\times10^{19}$ floating-point operations per evaluation, respectively. For 4000 evaluations at a sustained $50\times10^{12}$ floating-point operations per second per GPU, the dense operations take about $1.5\times10^6$ GPU hours. Adding the estimated $6\times10^5$ GPU hours for sampling gives roughly $2\times10^6$ GPU hours. Alternatively, scaling the measured 131 GH200 hours at $N=120$ as $N^6$ gives roughly $4\times10^7$ GPU hours. Both estimates depend on the assumed batch rule and work per step. A matrix-free solve that applies $S$ through its sample representation would instead require work proportional to $BP$ per iteration.

\subsection{Saving relative to standard t-VMC}
When the propagated quadratic inverse bias dominates, matching that contribution alone suggests $B_{\rm std}/B_{\rm LAMP}\simeq1/Q_\beta=K_{\rm eff}$ (Sec.~\ref{sec:final}). Near rank deficiency a change in conditioning can also affect the observed sample or wall-time saving. The shift bounds the inverse, and the leading endpoint bias in Eq.~\eqref{eq:stdtraj} can reinforce or cancel along the trajectory. At fixed $\beta$, decreasing $dt$ shortens $\tau$ and leaves the fixed-state factor $Q_\beta$ unchanged. At fixed positive $\tau$, $Q_\beta=dt/(dt+2\tau)$ decreases with the spacing, but deterministic lag can remain. Theorem~\ref{thm:global} proves convergence on a fixed time interval at fixed $B$ when $dt\to0$, $\tau\to0$ and $dt/\tau\to0$, under its smoothness and conditional sampling assumptions. Over a fixed duration $T$, either midpoint method uses order $T/dt$ velocity evaluations. Any additional cost difference depends on the batches and step sizes needed for the chosen observable and accuracy.

% Supplementary references are included in the shared bibliography above.

% Numerical coauthors: benchmark protocols, sampler and architecture settings, and per-instance results can be added here.

% \noindent\textcolor{red}{\emph{[Figure S1, editorial note. Insert the diamond-lattice panels for the individual-correlation deviations and the $N=192$ tensor-network comparison when their artwork is available. Restore the two main-text figure references when the panels are in place.]}}

\end{document}